\documentclass[aps,physrev,twocolumn,superscriptaddress,nofootinbib]{revtex4-2}

\usepackage{orcidlink}
\usepackage{graphicx}
\usepackage{dcolumn}
\usepackage{bm}
\usepackage{amsmath}
\usepackage{microtype}
 
\usepackage{hyperref}
\hypersetup{
        colorlinks=true,
        linkcolor=[rgb]{0.75 0.05 0.05},
        urlcolor=[rgb]{0.0 0.0 0.75},
        citecolor=[rgb]{0.0 0.0 0.75},
        breaklinks=true,
        }

\newcommand{\unitspace}{\ensuremath{\mskip\thinmuskip}}
\newcommand{\Msol}{\ensuremath{\mathrm{M_{\odot}}}}
\newcommand{\gccm}{\ensuremath{{\mathrm{g}\unitspace\mathrm{cm}^{-3}}}}

\newcommand{\nue}{\ensuremath{\nu_{e}}}
\newcommand{\nuebar}{\ensuremath{\bar{\nu}_{e}}}
\newcommand{\nux}{\ensuremath{\nu_{x}}}
\newcommand{\EtoX}{\ensuremath{\nue,\nuebar \to \nux} }
\newcommand{\XtoE}{\ensuremath{\nux \to\nue,\nuebar} }
\newcommand{\rhoc}{\ensuremath{\rho_{\mathrm{c}}} }

\begin{document}

\title{Collective neutrino flavor conversions in 2D supernova models:\\ Reversed explosion outcomes, higher energies, and more neutron-rich ejecta}

\author{Jakob Ehring~\orcidlink{0000-0003-2912-9978}}
\affiliation{\hbox{Institute of Physics, Academia Sinica, No.\,128, Sec.\,2, Academia Rd., 115201 Taipei City, Taiwan}}
\affiliation{Max-Planck-Institut f\"ur Physik, Boltzmannstra{\ss}e 8, 85748 Garching, Germany}
\affiliation{Max-Planck-Institut f\"ur Astrophysik, Karl-Schwarzschild-Stra{\ss}e~1, 85748 Garching, Germany}

\author{Sajad Abbar~\orcidlink{0000-0001-8276-997X}}
\affiliation{Max-Planck-Institut f\"ur Physik, Boltzmannstra{\ss}e 8, 85748 Garching, Germany}

\author{Hans-Thomas Janka~\orcidlink{0000-0002-0831-3330}}
\affiliation{Max-Planck-Institut f\"ur Astrophysik, Karl-Schwarzschild-Stra{\ss}e~1, 85748 Garching, Germany}
\affiliation{Institute of Theoretical Physics, Wroc\l{}aw University of Science and Technology, Wybrze\.{z}e Wyspia\'{n}skiego~27, 50-370 Wroc\l{}aw, Poland}

\author{Georg Raffelt~\orcidlink{0000-0002-0199-9560}}
\affiliation{Max-Planck-Institut f\"ur Physik, Boltzmannstra{\ss}e 8, 85748 Garching, Germany}

\begin{abstract}
Collective neutrino flavor conversions (FCs) can strongly affect core-collapse supernovae. Using a parametric treatment of maximally efficient FCs, we have performed 89 two-dimensional (2D) simulations of 16 progenitors spanning 9--40\,M$_\odot$, following exploding models well beyond shock revival. We find that FCs can trigger otherwise failed explosions and prevent otherwise successful ones. Remarkably, the impact on neutrino heating can reverse during the post-bounce evolution. During the first few hundred ms and again after shock revival, FCs tend to enhance postshock neutrino heating, whereas at intermediate times during continued accretion, they can reduce heating and suppress shock revival. Beyond their impact on explodability, FCs can substantially modify the properties of successful explosions. They can increase the explosion energy by up to a factor of ten and lead to more ejected matter with electron fractions $Y_e\sim0.5$ and neutron-rich matter with $Y_e$ well below 0.4, potentially increasing the yields of $^{56}$Ni and light r-process elements. Moreover, FCs can substantially reduce neutron-star masses. For an 11.20\,M$_\odot$ progenitor, we obtain a neutron star with an estimated radius- and thus equation-of-state-dependent gravitational mass of only 1.17--1.19\,M$_\odot$ in the final, cold state, compatible with the exceptionally low mass of the companion in the binary pulsar J0453+1559. It is the \emph{where} and \emph{when} of FCs in the supernova environment that can be decisive for the fate of collapsing stars and the properties of their explosions and remnants.
\end{abstract}

\maketitle

\section{\label{sec:Introduction}Introduction}

The collapse of the electron-degenerate core of a massive star terminates its hydrostatic evolution, often leading to a supernova (SN) explosion and the formation of a neutron star (NS) supported by repulsive nuclear forces.
If the explosion fails, a stellar-mass black hole (BH) can form instead.
Consistently describing the processes under these extreme conditions requires accounting for many aspects of high-energy physics.
The stellar core begins to collapse under its own gravity when its increasing temperature enables energetic gamma rays to photodisintegrate nuclei.
The infall velocity can reach tens of percent of the speed of light, general relativistic effects become significant, and the density inside the forming proto-neutron star (PNS) exceeds nuclear saturation.
Conditions for a QCD phase transition might even arise.

Under the conditions of the collapsed core, MeV-range neutrinos and antineutrinos of all flavors are abundantly produced.
Despite interacting only weakly, these elusive particles are trapped for several seconds, yet are the most efficient agents of energy and lepton-number transport, cooling and neutronizing the hot, compact remnant.
By heating the surrounding stellar plasma, neutrinos emitted from the PNS can revive the initially stalled core-bounce shock, launching an explosion~\cite{Bethe:1985sox, Janka:2012wk, Burrows:2012ew, Janka:2017vcp, Janka:2017vlw, Mezzacappa:2020lsn, Burrows2020a, Burrows:2020qrp, Mezzacappa:2020pkk, Raffelt:2025wty, Janka:2025tvf}.

A key challenge in modeling core-collapse SNe (CCSNe) is to treat neutrino propagation and flavor evolution in the extreme stellar medium.
Neutrino densities are so high that, in addition to traditional radiation-like propagation, mutual interactions play a crucial role.
In particular, coherent neutrino--neutrino forward scattering generates a substantial electroweak potential that can drive collective flavor conversions (FCs) with complex nonlinear dynamics \cite{Pantaleone:1992eq, Samuel:1993uw, Sigl:1993ctk, Pastor:2002we, Duan:2006an, Duan:2010bg, Tamborra:2020cul, Volpe:2023met, Johns:2025mlm, Fiorillo:2026gzy}.
Three types of flavor instabilities have been identified that can directly impact neutrino flavor transport: fast, slow, and collisional instabilities~\cite{Fiorillo:2025zio}.
The broader relevance of the recently identified \emph{phase-twist instability\/}~\cite{Fiorillo:2026bwb}, studied in the prompt neutrino burst of electron-capture SNe~\cite{Mukherjee:2026xyw}, remains to be explored.

\emph{Fast modes} or \emph{fast flavor conversions} (FFCs) have received the most attention, both in theoretical developments~\cite{Sawyer:2005jk, Sawyer:2015dsa, Sawyer:2008zs, Chakraborty:2016lct, Izaguirre:2016gsx, Capozzi:2017gqd, Airen:2018nvp, Yi:2019hrp, Abbar:2017pkh, Capozzi:2018clo, Chakraborty:2019wxe, Capozzi:2020kge, Padilla-Gay:2021haz, Johns:2023jjt, Fiorillo:2024bzm, Fiorillo:2024uki, Fiorillo:2024dik, Fiorillo:2025npi, Liu:2025muc, Fiorillo:2026jgw, Fiorillo:2026att, Fiorillo:2026lyz, Kost:2024esc, Kost:2025vyt, Johns:2025yxa, Kost:2026ckc} and numerical studies of astrophysical environments~\cite{Wu:2017qpc, Dasgupta:2016dbv, Wu:2017drk, Dasgupta:2018ulw, Abbar:2018shq, Glas:2019ijo, DelfanAzari:2019epo, Abbar:2019zoq, Morinaga:2019wsv, Johns:2019izj, George:2020veu, Abbar:2020qpi, Johns:2020qsk, Johns:2021taz, Capozzi:2020syn, Harada:2021ata, Nagakura:2021hyb, Nagakura:2022kic, Nagakura:2022xwe, Nagakura:2023mhr, Nagakura:2023xhc, Capozzi:2022dtr, Shalgar:2022rjj, Nagakura:2023wbf, Akaho:2023brj, Xiong:2024tac, Mukhopadhyay:2024zzl, Nagakura:2025hss, Nagakura:2023jfi, Froustey:2026vhm, Urquilla:2026bff}.
At the heart of both fast and slow instabilities is the distribution of the difference of lepton number (DLN)
\begin{equation}\label{eq:DLN}
    F_{\rm DLN}(E,\theta,\phi) = 
    \left(f_{\nue} - f_{\nuebar}\right) -  \left(f_{\nux} - f_{\bar{\nu}_x}\right),
\end{equation}
where $f_{\nu_\alpha}(E,\theta,\phi)$ is the distribution of flavor~$\alpha$, whereas $x$ denotes a heavy-lepton flavor.
Typically, $\nux$ and~$\bar{\nu}_x$ have similar distributions and are often treated identically.
The DLN distribution is locally stable if it has the same sign over the full $(E,\theta,\phi)$ phase space \cite{Dasgupta:2009mg, Morinaga:2021vmc, Johns:2024esf, Fiorillo:2024bzm, Dasgupta:2021gfs, Fiorillo:2025kko, Dasgupta:2025quc}.
On the other hand, if it has zero crossings, it spontaneously develops flavor coherence among neutrinos.
The defining feature of fast modes is that instabilities appear even in the limit of vanishing neutrino masses and then do not depend on energy.
In this case, it is necessary and sufficient \cite{Morinaga:2021vmc} that the energy-integrated DLN distribution 
\begin{equation}\label{eq:fast-modes}
    G_{\rm DLN}(\theta,\phi) = \int_0^\infty \frac{E^2\,\mathrm{d}E}{(2\pi)^2} F_{\rm DLN}(E,\theta,\phi)
\end{equation}
changes sign for some range of $(\theta,\phi)$, i.e., it needs to have an angular crossing.
One consequence is that the characteristic time and length scales of fast modes are set only by the neutrino flavor-number densities and can be as short as nanoseconds and centimeters in the decoupling region.
Local simulations suggest that FFCs lead to uncrossed asymptotic states \cite{Bhattacharyya:2020jpj, Wu:2021uvt, Richers:2021nbx, Richers:2021xtf, Richers:2022bkd, Bhattacharyya:2022eed, Zaizen:2022cik, Xiong:2023vcm, Xiong:2024pue, Liu:2024nku, Liu:2025tnf, George:2024zxz, Richers:2024zit}, a finding supported by quasi-linear theory within the neutrino flavor plasma framework~\cite{Fiorillo:2024qbl, Fiorillo:2026byh}.

\emph{Slow modes} or \emph{slow flavor conversions} (SFCs) were at the center of attention before the discovery of fast modes \cite{Samuel:1993uw, Pastor:2002we, Hannestad:2006nj, Duan:2006an, Duan:2010bg, Chakraborty:2016yeg}.
At that time, however, they were studied primarily as stationary neutrino flows that evolve as a function of radius far beyond the neutrinosphere.
Historically, the focus on FFCs diverted attention from the possible role of SFCs as space-time varying modes \cite{Fiorillo:2024pns, Fiorillo:2025ank} that can cause FCs even around the neutrino decoupling region.
For identical angular distributions for all species, one can define a DLN spectrum 
\begin{equation}\label{eq:slow-modes}
    \widetilde G_{\rm DLN}(\omega) = \int d\Omega\, F_{\rm DLN}(\omega,\theta,\phi).
\end{equation}
It is now a spectral crossing rather than an angular one that causes the instability.
Here $\omega = \Delta m^2/2E$ is the neutrino vacuum oscillation frequency with $E$ the neutrino energy and $\Delta m^2$ the mass-squared difference, for CCSN studies usually taken to be the atmospheric one.
In this context, antineutrinos are formally represented by modes with negative energy.
Unlike for fast instabilities, the growth rates depend on the vacuum oscillation frequency.
Although SFCs develop more slowly than FFCs, their characteristic timescales can still be shorter than those of the SN dynamics.
In a realistic CCSN situation of different angular distributions between $\nu_e$, $\bar\nu_e$ and $\nu_x$, fast and slow instabilities need not cleanly separate \cite{DedinNeto:2023ykt, Shalgar:2020xns}.

The conditions for SFCs are quite generic in CCSNe: heavy-lepton neutrinos typically dominate the spectra at higher energies, whereas electron-flavor neutrinos dominate at lower energies.
Slow instabilities were indeed found to develop outside the PNS before the onset of fast ones in spatially extended simulations~\cite{Shalgar:2024gjt} and can appear within a few tens of ms after core bounce~\cite{Fiorillo:2025gkw}.
In the latter work, slow instabilities were studied analytically using spectra for individual propagation directions rather than an angle-integrated spectrum, given the strong directionality of slow modes when they first appear.
However, their relatively small growth rates make them particularly sensitive to matter gradients that can limit their overall amplification \cite{Fiorillo:2026tee}, an effect that can also be relevant for FFCs \cite{Sigl:2021tmj, Bhattacharyya:2025gds, Zaizen:2026wvj}.

Very recently it was realized that slow instabilities can be driven not only by neutrino mass differences through $\omega$, but also by the nonlocal refractive effect of the finite $W$-boson mass~\cite{Fiorillo:2026bce}, which can significantly exceed $\omega$ in the neutrino decoupling region at early times.
Yet another competitive refractive contribution comes from virtual beta processes \cite{Fiorillo:2026ext}.

\emph{Collisional flavor instabilities} (CFIs) arise from differences in the interaction rates of $\nue$ and $\nuebar$ ~\cite{Johns:2021qby, Padilla-Gay:2022wck, Lin:2022dek, Xiong:2022zqz, Liu:2023pjw}, possibly causing new forms of nonlinear evolution~\cite{Liu:2026bmw}.
In contrast to the refractive origin of fast and slow instabilities, CFIs are driven by collisions, whose rates scale as $\mathcal{O}(G_F^2)$.
It remains unclear whether CFIs can lead to substantial FCs in the CCSN environment~\cite{Wang:2025vbx, Roux:2026dqy}. 

Studies of local FCs cannot establish their significance for overall CCSN evolution.
A self-consistent treatment in global simulations remains computationally prohibitive.
An early attempt to combine flavor evolution with CCSN dynamics~\cite{Stapleford:2019yqg} was to calculate SFC probabilities alongside neutrino-hydrodynamic simulations with the \textsc{Agile-Boltztran} code~\cite{Liebendoerfer:2002xn}.
The impact was small, perhaps because the single-angle approximation misses certain flavor instabilities.
Moreover, the simulations were spherically symmetric and did not include FFCs.

Following a different philosophy, we subsequently used a parametric FC treatment in spherically symmetric (1D) and axially symmetric (2D) CCSN simulations~\cite{Ehring:2023lcd, Ehring:2023abs}.
These studies demonstrated that FCs can enhance both neutrino heating and cooling in different regions of the SN core.
In exploding models, FCs were found to facilitate shock revival and generally increase explosion energies, whereas in non-exploding models, they further hindered shock expansion and accelerated PNS contraction.
These findings were later confirmed by other authors~\cite{Mori:2025cke}.

By contrast, Refs.~\cite{Wang:2025nii, Wang:2025ihh} found only minor effects using a more elaborate FFC treatment with reconstructed angular distributions to detect crossings, asymptotic box-like flavor distributions~\cite{Zaizen:2022cik, Richers:2024zit}, and a BGK formalism \cite{Nagakura:2023jfi} to account for nonzero conversion timescales.
However, the small dynamical impact may not be generic~\cite{Akaho:2026kff}.
Shock revival occurred early, and conditions favorable for FFCs emerged only late, primarily in the preshock region.
Unlike moment-based transport schemes, which rely on reconstructed angular distributions, Boltzmann transport can directly identify angular crossings, provided sufficient angular resolution.
Despite much higher computational cost, this approach was recently employed in 2D simulations of several progenitors~\cite{Akaho:2026kff}, confirming the original trends reported in Refs.~\cite{Ehring:2023lcd, Ehring:2023abs}.

More recently, the impact of FCs on explodability has been investigated for a much larger set of progenitors using 1D simulations with an effective treatment of postshock turbulence and a parametric FC description similar to ours~\cite{Gogilashvili:2026epg, Gogilashvili:2026kef}.
In particular, FCs were found to substantially increase the fraction of failed explosions and thus of BH-forming collapses.

Here we extend our previous 2D study with a parametric FC treatment~\cite{Ehring:2023abs} by performing 89 simulations of 16 progenitors spanning 9--40\,M$_\odot$, the largest progenitor set considered in multidimensional CCSN simulations that include FCs.
As detailed later, we deliberately adopt a parametric approach to explore the consequences of FCs without committing to a specific mechanism, thus also covering the potential effects of slow modes, which are expected to be ubiquitous in the CCSN environment.
Beyond confirming that FCs can help or hinder shock revival, we show that they can even reverse the explosion outcome in both directions.
In other words, depending sensitively on progenitor properties, they can cause explosions of otherwise failing models, or prevent them for otherwise exploding ones.
By following exploding models well beyond shock revival, we also investigate the impact of FCs on explosion energies, NS masses, and nucleosynthesis conditions in the ejecta.

In Sec.~\ref{sec:motivation}, we first describe and motivate our parametric FC treatment.
Section~\ref{sec:Numerics} describes our numerical setup.
Section~\ref{sec:Results} reports our results on how FCs impact explodability, explosion energies, ejecta properties, and NS masses.
We summarize and conclude in Sec.~\ref{sec:Summary}.

\section{Parametric Treatment of Flavor Conversions}
\label{sec:motivation}

A major advantage of a parametric FC treatment in CCSN simulations is that it allows one to systematically explore their physical effects.
The impact on CCSNe is complex and highly nonlinear, and conversions in different SN regions can have competing effects.
By varying the conditions under which FCs occur, we can disentangle these effects and identify the physical mechanisms responsible for changes in CCSN evolution.
Therefore, despite recent advances in incorporating more elaborate FC treatments into global simulations~\cite{Wang:2025nii, Wang:2025ihh, Akaho:2026kff}, we retain our original parametric approach~\cite{Ehring:2023lcd}.

This treatment is based on three assumptions.
(i)~FCs occur wherever the matter density $\rho$ is below a prescribed threshold $\rhoc$, fixed for each simulation.
(ii)~FCs proceed instantaneously, with the prescription applied in every eligible grid cell after each time step.
(iii)~Maximal flavor equipartition occurs in each energy bin subject to lepton-number conservation for each flavor.
Specifically, the less abundant of $\nue$ and $\nuebar$ equilibrates with the heavy-lepton species, while the excess of the more abundant species is retained.
The prescription conserves total energy and momentum and respects the Pauli exclusion principle.
These simple algebraic manipulations add negligible computational overhead.
For explicit expressions, see Sec.~II\,C of Ref.~\cite{Ehring:2023lcd}.
By varying $\rhoc$, our only free parameter, we can probe the impact of FCs in different regions.

A further advantage of this approach is its independence from a specific FC mechanism.
In particular, it allows us to explore the impact of SFCs, which, as discussed earlier, are expected to be widespread in the CCSN environment and may occur significantly earlier than FFCs.
However, slow-mode instabilities do not necessarily imply substantial FCs, since the amplification of unstable modes may be limited by matter gradients~\cite{Fiorillo:2026tee}.
This is particularly relevant near the PNS surface, where densities vary rapidly.
Using the matter density as a proxy for the distance from this surface provides a simple means of probing the consequences of SFCs.
Moreover, our flavor equilibration prescription is motivated by the nonlinear outcome of SFCs~\cite{Padilla-Gay:2025tko}.

More elaborate treatments in global CCSN simulations also involve considerable uncertainties.
In moment-based neutrino transport schemes, the identification of angular crossings relies on the reconstruction of angular distributions, which depends on the choice of closure~\cite{Cornelius:2025tyt}.
Shallow crossings may be missed, and spurious ones may be found.
The assumptions underlying conventional closures may no longer apply once FCs modify the angular distributions.
Boltzmann transport avoids the need for such reconstructions but entails substantially higher computational costs and is limited by angular resolution~\cite{Akaho:2026cci}.
Thus, even prescriptions without explicit free parameters rely on modeling choices and approximations.

With our generic prescription we can also explore hypothetical scenarios.
For example, nonstandard neutrino--neutrino interactions could induce FCs deep inside the PNS~\cite{Abbar:2022jdm}.
Such conversions can also leave characteristic imprints on the gravitational-wave signal~\cite{Ehring:2024mjx}.

Our prescription, of course, has limitations.
A recent comparison of subgrid models for FFCs~\cite{Akaho:2025giw} found that flavor equipartition is a reasonable approximation for outgoing neutrinos but can be less adequate for ingoing ones.
Recent quantum-kinetic simulations in a time-dependent environment also reveal limitations of subgrid prescriptions for FFCs, particularly in reproducing coherent flavor swaps~\cite{Xiong:2026bmo}.
The characteristic timescales of SFCs can be comparable to neutrino travel times across grid cells at typical spatial resolutions in global simulations.
The separation of scales underlying our assumption of instantaneous FCs is therefore less readily justified for SFCs than for FFCs.
Moreover, recent studies of asymptotic flavor distributions resulting from SFCs in multi-energy neutrino gases~\cite{Goimil-Garcia:2026flm, Chen:2026oym} have reached somewhat conflicting conclusions.
Maximal flavor equipartition should thus be regarded only as an exploratory approximation.

\section{Numerical Setup}
\label{sec:Numerics}

\begin{table*}
\caption{
Model set produced in this study. $M_{\mathrm{ZAMS}}$ is the zero-age main-sequence mass of the progenitor, $\xi_{2.0}$ is the compactness of the precollapse star at an enclosed mass of 2.0\,M$_\odot$, $n_{\theta}$ is the number of angular zones of our 2D polar grid, $t_{\mathrm{2D}}$ is the time after bounce when the model was mapped from a 1D grid to a 2D grid, and the last column provides a list of investigated models for different values of the threshold density $\rhoc$, including the noFC reference case.
\label{tab:ModelOverview}}
\begin{ruledtabular}
\begin{tabular}{ c  c  c  c  c  c }
        &  $M_{\mathrm{ZAMS}}$ &  $\xi_{2.0}$ &  $n_{\theta}$ &  $t_{\mathrm{2D}}$ &  FC parameters \\
        &      [\Msol]         &              &               &           [ms]     &                \\
\hline
\hline
M9.00    & 9.00  \cite{Woosley2015a}  &  $4.6\times10^{-5^{\phantom{3}}}$ &  90 & 0 & noFC, 1e09, 1e10, 1e11, 1e12, 1e13, 1e14 \\
M11.20   & 11.20 \cite{Woosley2002a}  &                0.01 &  90 & 0 & noFC, 1e09, 1e10, 1e11, 1e12, 1e13, 1e14 \\
\hline
M12.00   & 12.00 \cite{Sukhbold2018a} &                0.13 & 120 & 5 & noFC, 1e09, 1e10, 1e11, 1e12, 1e13, 1e14 \\
M13.00   & 13.00 \cite{Sukhbold2018a} &                0.25 & 120 & 5 & noFC, 1e09, 1e10,       1e12, 1e13       \\
M14.00   & 14.00 \cite{Sukhbold2018a} &                0.24 & 120 & 5 & noFC, 1e09, 1e10, 1e11, 1e12, 1e13, 1e14 \\
M15.00   & 15.00 \cite{Sukhbold2018a} &                0.34 & 120 & 5 & noFC, 1e09, 1e10,       1e12, 1e13       \\
M16.00   & 16.00 \cite{Sukhbold2018a} &                0.19 & 120 & 5 & noFC, 1e09, 1e10, 1e11, 1e12, 1e13, 1e14 \\
M17.00   & 17.00 \cite{Sukhbold2018a} &                0.44 & 120 & 5 & noFC, 1e09, 1e10,       1e12, 1e13       \\
M18.00   & 18.00 \cite{Sukhbold2018a} &                0.23 & 120 & 5 & noFC, 1e09, 1e10, 1e11, 1e12, 1e13, 1e14 \\
M19.00   & 19.00 \cite{Sukhbold2018a} &                0.29 & 120 & 5 & noFC, 1e09, 1e10, 1e11, 1e12, 1e13       \\
\hline
M20.00   & 20.00 \cite{Woosley2007a}  &                0.47 &  90 & 0 & noFC, 1e09, 1e10, 1e11, 1e12, 1e13, 1e14 \\
\hline
M21.00   & 21.00 \cite{Sukhbold2018a} &                0.71 & 120 & 5 & noFC, 1e09, 1e10,       1e12, 1e13       \\
M23.00   & 23.00 \cite{Sukhbold2018a} &                0.39 & 120 & 5 & noFC, 1e09, 1e10,       1e12, 1e13       \\
M25.00   & 25.00 \cite{Sukhbold2018a} &                0.52 & 120 & 5 & noFC, 1e09, 1e10                         \\
M26.99   & 26.99 \cite{Sukhbold2018a} &                0.56 & 120 & 5 & noFC, 1e09, 1e10                         \\
\hline
M40.00   & 40.00 \cite{Sukhbold2016b} &                0.76 & 120 & 5 & noFC, 1e09, 1e10                                          
\end{tabular}
\end{ruledtabular}
\end{table*}

\begin{figure*}
    \centering
    \includegraphics{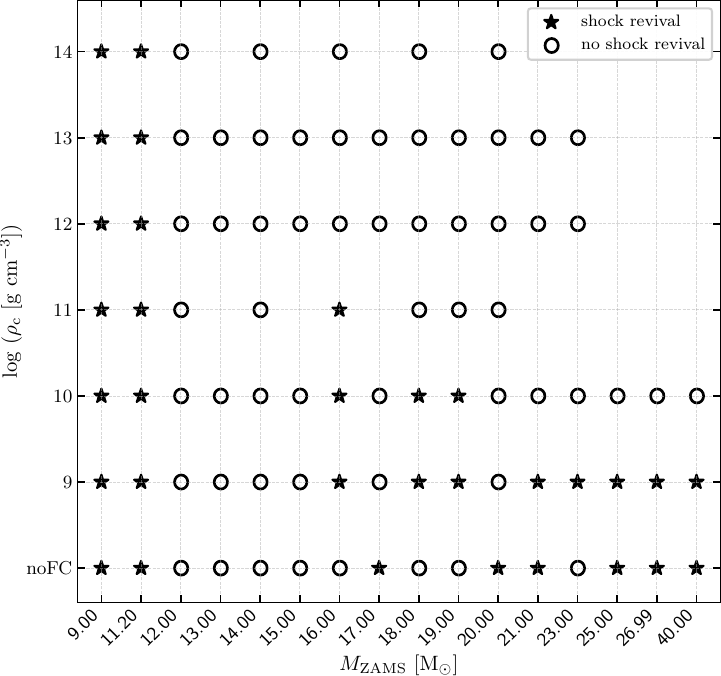}
    \caption{
    Overview of our model set and outcomes. The progenitor mass is given on the $x$-axis, while the $y$-axis shows the critical density for FCs. Stars represent successful explosions (see also Table~\ref{tab:ExplodingModels}) and open circles represent no shock revival. For all progenitors we have also performed reference simulations with no FC, which are shown in the lowest row.
    }
    \label{fig:modelOverview}
\end{figure*}

Our 2D simulations were performed with the \textsc{Alcar} code~\cite{PhDObergaulinger2008, Just:2015fda, Just:2018djz}, using a spherical polar grid.
The hydrodynamic equations are solved with a higher-order finite-volume approach based on a Godunov scheme.
They are closed with the microphysical SFHo equation of state (EoS) of Ref.~\cite{Steiner2013b}, extended to a minimum temperature of $10^{-3}$\,MeV.
Matter is always assumed to be in nuclear statistical equilibrium.
In our nonrelativistic hydrodynamics solver, the source term for gravity is treated by a multipole expansion of the 2D Newtonian potential with the monopole represented by Case~A of Ref.~\cite{Marek2006a} to account for general relativistic effects.

Energy-dependent neutrino transport is calculated using a time-explicit M1 scheme, also taking into account corrections due to general relativistic redshift and time dilation~\cite{Rampp2002a}.
The scheme evolves the first two angular moments of the neutrino specific intensity instead of solving the higher-dimensional Boltzmann equation.
The necessary closure is calculated by an algebraic equation, specifically the Minerbo closure~\cite{Minerbo1978a}.
\textsc{Alcar} evolves three species of neutrinos, $\nue$, $\nuebar$, and $\nux$, where the last represents all four species of heavy-lepton neutrinos and antineutrinos, which are treated equally because their interactions in SN matter are very similar.

The equations of hydrodynamics and neutrino transport are coupled by source terms that describe interactions between the neutrinos and the stellar fluid.
Specifically, we take into account charged- and neutral-current interactions on nucleons \cite{Bruenn1985a, Mezzacappa1993a, Horowitz2002a, Horowitz2017a}, absorption and emission of $\nue$ on nuclei \cite{Bruenn1985a, Mezzacappa1993a}, coherent scattering with nuclei \cite{Bruenn1997a, Horowitz1997a}, scattering with electrons and positrons \cite{Bruenn1985a, Yueh1977b, Cernohorsky1994a}, and thermal creation of neutrino-antineutrino pairs by electron-positron annihilation and nucleon-nucleon bremsstrahlung \cite{Pons1998a, Hannestad1998d}.
Notice that our first 2D study \cite{Ehring:2023abs} did not include many-body corrections for scattering~\cite{Horowitz2017a} and the evolutions differ slightly for the same progenitors.
The corrections were included in our gravitational-wave study \cite{Ehring:2024mjx}.

To include FCs, we use the prescription described in Sec.~\ref{sec:motivation} that we developed earlier \cite{Ehring:2023lcd}.
The threshold density $\rhoc$ is systematically varied in simulations of different progenitors to explore the impact of maximally efficient FCs in different regions of the SN core.

For the present study, we performed 89 simulations in 2D, initialized with 16 progenitors spanning the range 9.00--40.00 $\Msol$ of zero-age main-sequence (ZAMS) masses.
We investigated FCs in the preshock, heating, and cooling regions and inside the PNS.
In Table~\ref{tab:ModelOverview}, we summarize the selected progenitors.
We show their pre\-collapse compactness, $\xi_M = (M/\mathrm{M}_\odot)(R_M/1000\,\mathrm{km})^{-1}$, at an enclosed mass of $M = 2.0$\,M$_\odot$ with corresponding radius $R_M$, the angular resolution of the 2D grid, the time of mapping from spherical to axial symmetry, and the considered values for the threshold density $\rhoc$.
Figure~\ref{fig:modelOverview} provides a graphical representation. 

For roughly half of the progenitors (9.00, 11.20, 12.00, 14.00, 16.00, 18.00, and 20.00\,M$_\odot$) we computed full sets of simulations, at first without FCs (noFC), and then using $\rhoc \in \{ 10^{9}, 10^{10}, 10^{11}, 10^{12}, 10^{13}, 10^{14} \}\, \gccm$.
For six other progenitors (13.00, 15.00, 17.00, 19.00, 21.00, and 23.00\,M$_\odot$), besides noFC we restricted the simulations to the most interesting choices of $\rhoc \in \{ 10^{9}, 10^{10}, 10^{12}, 10^{13} \}\,\gccm$, where FCs tend to enhance the heating, cooling, or PNS convection most strongly.
For the 19.00\,M$_\odot$ progenitor we additionally included $\rhoc=10^{11}\,\gccm$.
For the three most massive progenitors (25.00, 26.99, and 40.00\,M$_\odot$), we considered only noFC and $\rhoc \in \{10^9,10^{10}\}\,\gccm$.

The model names combine the progenitor mass and the threshold density $\rhoc$ (FC parameter) in scientific notation.
For example, the simulation of the 9.00\,M$_\odot$ progenitor with FCs at densities $\rho<10^9$\,\gccm\ is called M9.00-1e09.
Models without FCs receive the suffix noFC instead.

All simulations were continued until at least 500\,ms after bounce.
For the exploding models, we followed the evolution until at least 500\,ms after the onset of the explosion or until BH formation in the M40.00 models to fully capture the early rise of the explosion energy and the early phase of developing neutrino-heated ejecta.\footnote{M26.99-1e09 was evolved only for 402\,ms beyond $t_\mathrm{expl}$, at which time the code crashed. We did not yet fix the underlying problem.}
For all non-exploding progenitors we continued the noFC models until 1.5\,s after bounce to avoid missing late-time shock revival seen in some other cases. M17.00-1e09 and M20.00-1e09 (where the noFC cases showed shock revival close to 1\,s after bounce or even later) as well as M23.00-noFC were even evolved up to 2\,s.

\begin{figure*}
    \centering
    \includegraphics{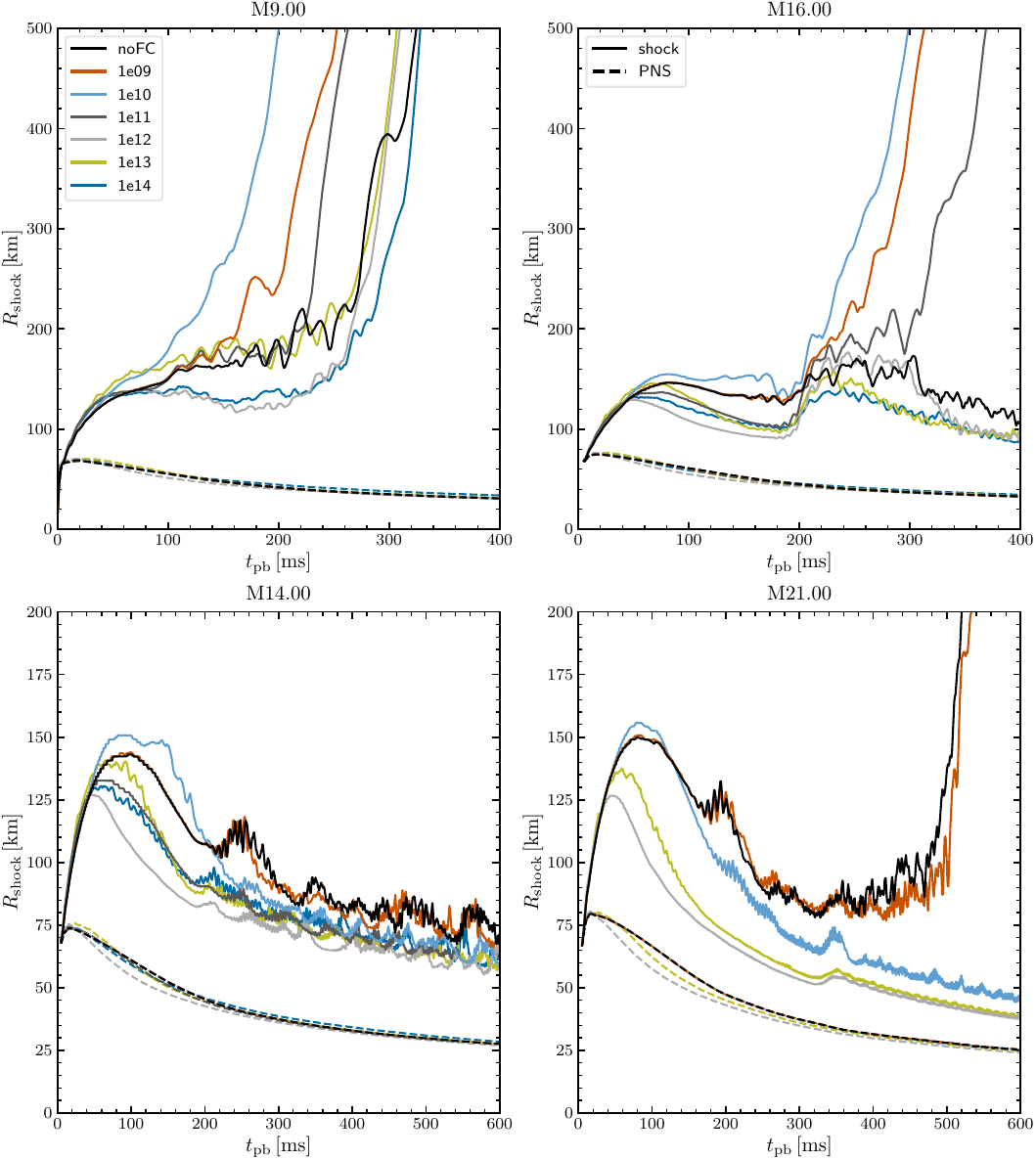}
    \caption{
    Evolution of the mean shock radius and PNS radius vs.\ post-bounce time for core-collapse simulations of selected progenitors.
    FCs in the postshock region tend to increase the neutrino heating at early times.
    In progenitors that possess favorable conditions for shock revival at early times (top row), this can enhance (top left) or enable (top right) the explosion.
    In massive progenitors (lower panels) the mass-accretion rate onto the PNS is so high and therefore the mean energies of the accretion-produced $\nu_e$ and $\bar\nu_e$ rise so quickly that \XtoE conversions cannot increase the neutrino heating.
    Moreover, FCs inside the PNS (in particular in the 1e12 and 1e13 models) enhance the neutrino loss and accelerate PNS contraction. Note that in model M21.00-1e09 (orange line, bottom right), FCs are effectively restricted to the preshock region and therefore practically have no influence on the dynamics before shock revival.
    }
    \label{fig:ShockRadiiOverview}
\end{figure*}

\begin{table}[!]
\caption{
Properties of all simulations that feature successful shock revival. $t_{\mathrm{expl}}$ is the time of shock revival, which we define as the time when the angle-averaged shock radius reaches 400\,km. The calculations were continued until $t_\mathrm{fin}$, which is at least 500\,ms after $t_\mathrm{expl}$. Two of the 40\,M$_\odot$ models (M40.00-noFC and M40.00-1e09) show shock revival, but their PNSs collapse to a BH within about 150\,ms after $t_{\mathrm{expl}}$. Note that in model M11.20-1e14, the average shock radius reaches 400\,km already at $t_{\mathrm{pb}}\approx 210$\,ms, but transiently retreats before expanding again. For this model the listed time corresponds to the second (and final) outward shock crossing through the radius of 400\,km. \smash{$E^{\mathrm{diag}}_{\mathrm{expl}}$} is the ``diagnostic'' explosion energy (i.e., not including the binding energy of the matter ahead of the SN shock), $M_{\mathrm{PNS,b}}$ is the baryonic PNS mass, and $M_{\mathrm{PNS,g}}$ is the gravitational mass of the PNS according to Eq.~(\ref{eq:mpnsgrav}), all computed at time $t_\mathrm{fin}$ when the simulations were stopped.
\label{tab:ExplodingModels}}
\begin{ruledtabular}
\begin{tabular}{ c  c  r  c  c  c }
Label  & $t_{\mathrm{expl}}$  & $t_{\mathrm{fin}}$  & $E^{\mathrm{diag}}_{\mathrm{expl}}$  & $M_{\mathrm{PNS,b}}$  & $M_{\mathrm{PNS,g}}$   \\
       &        [ms]          &        [ms]         &               [B]                    &        [\Msol]         &        [\Msol]            \\
\hline
\hline
M9.00-noFC         &  311 &  820 & 0.05 &   1.361 &   1.316 \\
M9.00-1e09         &  229 &  730 & 0.15 &   1.349 &   1.308 \\
M9.00-1e10         &  188 &  697 & 0.25 &   1.338 &   1.299 \\
M9.00-1e11         &  247 &  755 & 0.14 &   1.349 &   1.308 \\
M9.00-1e12         &  299 &  810 & 0.11 &   1.354 &   1.310 \\
M9.00-1e13         &  297 &  810 & 0.10 &   1.354 &   1.311 \\
M9.00-1e14         &  321 &  829 & 0.11 &   1.355 &   1.314 \\
\hline
M11.20-noFC        &  263 &  787 & 0.05 &   1.361 &   1.317 \\
M11.20-1e09        &  144 &  649 & 0.29 &   1.306 &   1.270 \\
M11.20-1e10        &  120 &  624 & 0.51 &   1.291 &   1.257 \\
M11.20-1e11        &  143 &  672 & 0.32 &   1.311 &   1.274 \\
M11.20-1e12        &  151 &  656 & 0.18 &   1.327 &   1.289 \\
M11.20-1e13        &  128 &  634 & 0.31 &   1.301 &   1.267 \\
M11.20-1e14        &  287 &  790 & 0.06 &   1.367 &   1.326 \\
\hline
M16.00-1e09        &  299 &  805 & 0.23 &   1.659 &   1.597 \\
M16.00-1e10        &  284 &  795 & 0.26 &   1.650 &   1.590 \\
M16.00-1e11        &  358 &  864 & 0.19 &   1.670 &   1.605 \\
\hline
M17.00-noFC        & 1399 & 1900 & 0.36 &   2.172 &   2.006 \\
\hline
M18.00-1e09        &  370 &  882 & 0.20 &   1.651 &   1.585 \\
M18.00-1e10        &  305 &  892 & 0.25 &   1.643 &   1.578 \\
\hline
M19.00-1e09        &  363 &  881 & 0.27 &   1.752 &   1.679 \\
M19.00-1e10        &  350 &  855 & 0.28 &   1.751 &   1.680 \\
\hline
M20.00-noFC        & 1002 & 1520 & 0.36 &   2.126 &   1.984 \\
\hline
M21.00-noFC        &  552 & 1065 & 0.97 &   2.285 &   2.155 \\
M21.00-1e09        &  569 & 1075 & 1.32 &   2.316 &   2.180 \\
\hline
M23.00-1e09        &  602 & 1155 & 0.34 &   1.949 &   1.849 \\
\hline
M25.00-noFC        &  940 & 1450 & 0.56 &   2.149 &   2.011 \\
M25.00-1e09        &  837 & 1350 & 0.76 &   2.127 &   1.996 \\
\hline
M26.99-noFC        &  788 & 1300 & 0.50 &   2.164 &   2.031 \\
M26.99-1e09        & 1225 & 1627 & 0.43 &   2.267 &   2.101 \\
\hline
M40.00-noFC$^{a}$  &  515 &  693 & 0.74 &   2.412 &   2.294 \\
M40.00-1e09$^{a}$  &  535 &  676 & 0.71 &   2.414 &   2.297 \\
\end{tabular}
\end{ruledtabular}
\raggedright
$^{a}$ BH formation at the end of the simulation. $\phantom{\int_a^b}\!\!\!\!\!\!\!\!\!$
The masses listed for $M_{\mathrm{PNS,b}}$ and $M_{\mathrm{PNS,g}}$ are for the PNS just before its collapse to a BH.
\end{table}

\begin{figure*}
    \centering
    \includegraphics{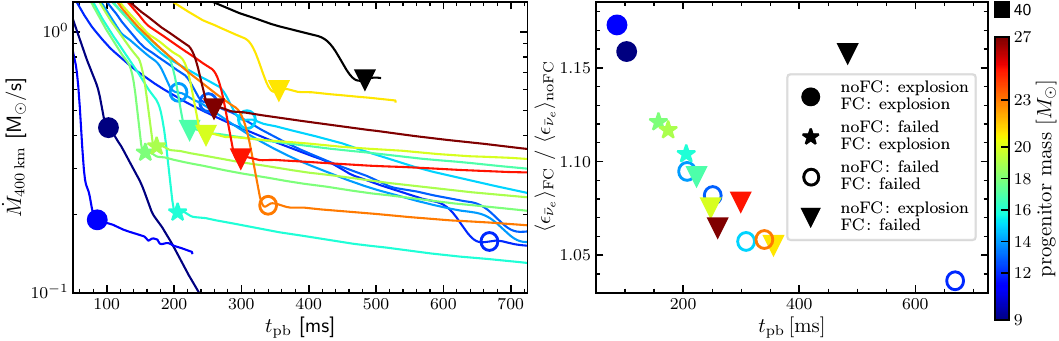}
    \caption{
        Left panel: Mass-accretion rates at 400\,km for the noFC models, color-coded by the ZAMS mass.
        Right panel: Enhancement of the mean energies of $\bar{\nu}_e$ due to FCs in the 1e10 models at the post-bounce times marked by colored symbols in the left panel.
        The different symbols correspond to different types of explosion behavior of the noFC models and the FC cases with density threshold of $\rho_\mathrm{c} = 10^{10}$\,g\,cm$^{-3}$.
        The mean energies are computed as angular averages of the mean energies measured at 400\,km in the laboratory frame, corrected for gravitational redshift to infinity.
        The marker on each line is placed at the time when the density jump associated with a composition interface (typically the Si/O or Si/Si+O interface in the progenitor) passes the radius of 400\,km as the star collapses.
        The accretion of the density step causes a drop in the mass-accretion rate, thus leading to a reduction of the ram pressure ahead of the shock.
        This triggers an expansion of the shock front and often initiates the explosion.
        The $\nu_e$ energies follow a similar trend to the $\bar\nu_e$ energies, but with an energy ratio $\langle \epsilon_{\nu_e} \rangle_{\mathrm{FC}} / \langle \epsilon_{\nu_e} \rangle_{\mathrm{noFC}}$ that is generally $\sim$\,0.05 lower.
        FC-assisted or enabled explosions exhibit early accretion of the composition interface and a mean energy increase of $\gtrsim 10\%$.
        Conversely, an energy increase of $\lesssim 10\%$ mostly results in failed or prevented shock revival. The only outlier is connected to the M40.00 models, where the collapse to a BH occurs roughly 200\,ms after the accretion of the composition interface (see text for more details).  Note that M23.00-noFC as well as M23.00-1e10 fail to explode, for which reason M23.00 is marked by an orange open circle. Nevertheless, this model is a special case, because its 1e09 version shows successful shock revival enabled by FCs, as detailed in Sect.~\ref{sec:SNoutcome} and illustrated in Fig.~\ref{fig:M_PNS_over_time}.
    }
    \label{fig:MeanEnergiesComposition}
\end{figure*}

\begin{figure}
    \centering
    \includegraphics{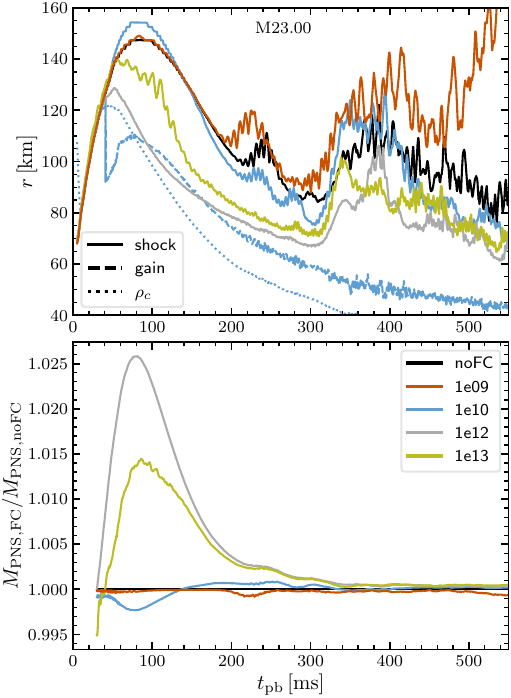}
    \caption{
        Time evolution of the shock radius and enhanced mass accretion onto the PNS.
        Top panel: FCs constrained to the heating region can enable shock revival (M23.00-1e09), whereas FCs in the cooling region work against shock revival (M23.00-1e10, M23.00-1e12, M23.00-1e13).
        For M23.00-1e10, we additionally show the radius where FCs start ($\rho_{\mathrm{c}}$ trajectory, dotted) and the gain radius (dashed), which cross at $t_{\mathrm{pb}}\sim 80$\,ms.
        Lower panel: Ratio of the PNS mass between models with and without FCs.
        If FCs occur in the cooling region, the PNS becomes more massive than in the noFC model and the SN shock retreats to a smaller radius (as clearly visible in the M23.00-1e12 and M23.00-1e13 models).
        In the M23.00-1e10 model, the PNS mass is initially lower than in the noFC model, because early after bounce FCs occur only in the heating region. However, when FCs begin to affect the cooling region (at $\sim$\,80\,ms), the PNS mass starts to increase and ultimately exceeds that of the noFC case.
    }
\label{fig:M_PNS_over_time}
\end{figure}

\section{Numerical Results}
\label{sec:Results}

Our simulations show that neutrino FCs have diverse effects on the outcome of core collapse.
Notably, FCs can turn failed explosions into successful ones and vice versa.
Furthermore, they can substantially increase explosion energies, particularly for low-mass progenitors, yield more neutron-rich ejecta for most of our progenitors, and significantly reduce the masses of compact remnants.

\subsection{Effects on SN outcome}
\label{sec:SNoutcome}

We find that the effects of FCs on neutrino heating in the \emph{gain} region can be understood in terms of three phases.
In the \textit{first phase}, shortly after bounce and for roughly the first 200--300\,ms, FCs enhance neutrino heating because on the high-energy side of the spectrum, heavy-lepton neutrinos dominate and \XtoE conversions occur.
This effect is clearest in simulations with the lowest-mass progenitors, M9.00 and M11.20 (see the M9.00 models in Fig.~\ref{fig:ShockRadiiOverview} and the M11.20 models in Fig.~\ref{fig:shock-radii-all-models} of the Appendix) and was also previously noted in Refs.~\cite{Ehring:2023abs, Mori:2025cke}.
While FCs do not alter the ultimate core-collapse outcome in these models, they nevertheless drive earlier and more energetic explosions.
Earlier explosions are quite common in models with FCs, but there are exceptions (e.g., M9.00-1e14 and M11.20-1e14 explode slightly later than their noFC counterparts; Table~\ref{tab:ExplodingModels}), and the onset of the explosions is also affected by stochastic variations connected to hydrodynamic instabilities in the postshock region and shock-radius fluctuations.

We also observe that several of our models (M16.00, M18.00, and M19.00) fail to explode without FCs, but are getting close to shock revival when the Si/Si+O composition interface is accreted through the shock (Fig.~\ref{fig:shock-radii-all-models}).
This interface is characterized by a pronounced density step, and at the time of its accretion, the ram pressure of the infalling material drops sharply, providing favorable conditions for an explosion.
In these models, FCs in the gain region enhance the heating enough to tip the balance and to trigger shock revival (see models M16.00-1e09, M16.00-1e10, and M16.00-1e11 in Fig.~\ref{fig:ShockRadiiOverview}).

\begin{figure*}
    \centering
    \includegraphics{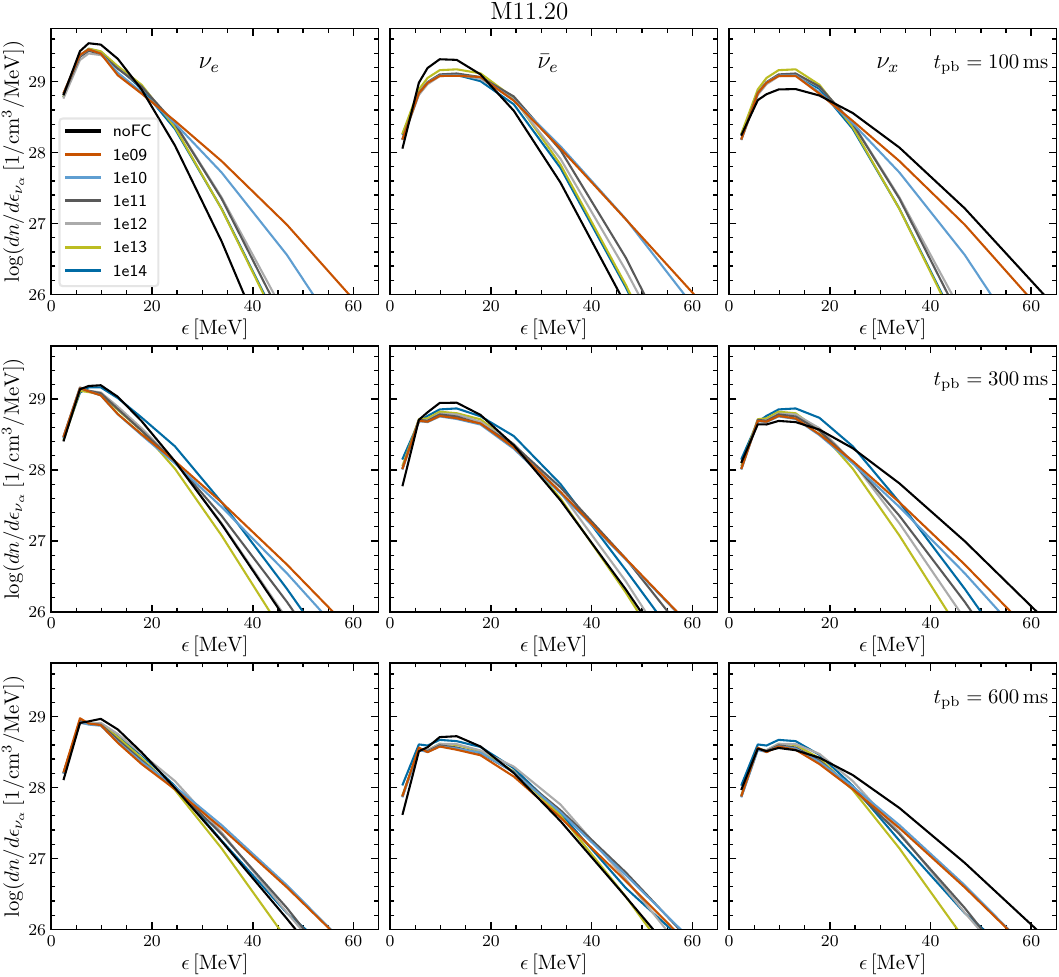}
    \caption{
    Neutrino spectra, averaged over all viewing directions, of the exploding 11.2\,M$_\odot$ models in the comoving frame of the stellar plasma at a radius of 400\,km. Each column corresponds to a different neutrino species (left to right $\nue$, $\nuebar$, $\nux$) and each row to a different post-bounce time (top to bottom: 100\,ms, accretion phase; 300\,ms, shortly after shock revival; 600\,ms, early phase of the explosion). Colors indicate different values of $\rhoc$. FCs lead to an enhanced spectral peak of $\nux$ and reduced spectral peaks of $\nue$ and $\nuebar$ due to \EtoX conversions, whereas above an energy of $\sim$\,20--25\,MeV they lift the spectral tails of $\nue$ and $\nuebar$ by \XtoE conversions at the expense of the tails of the $\nux$ spectra.
    }
    \label{fig:Spectra_M11.2}
\end{figure*}

\begin{figure*}
    \centering
    \includegraphics{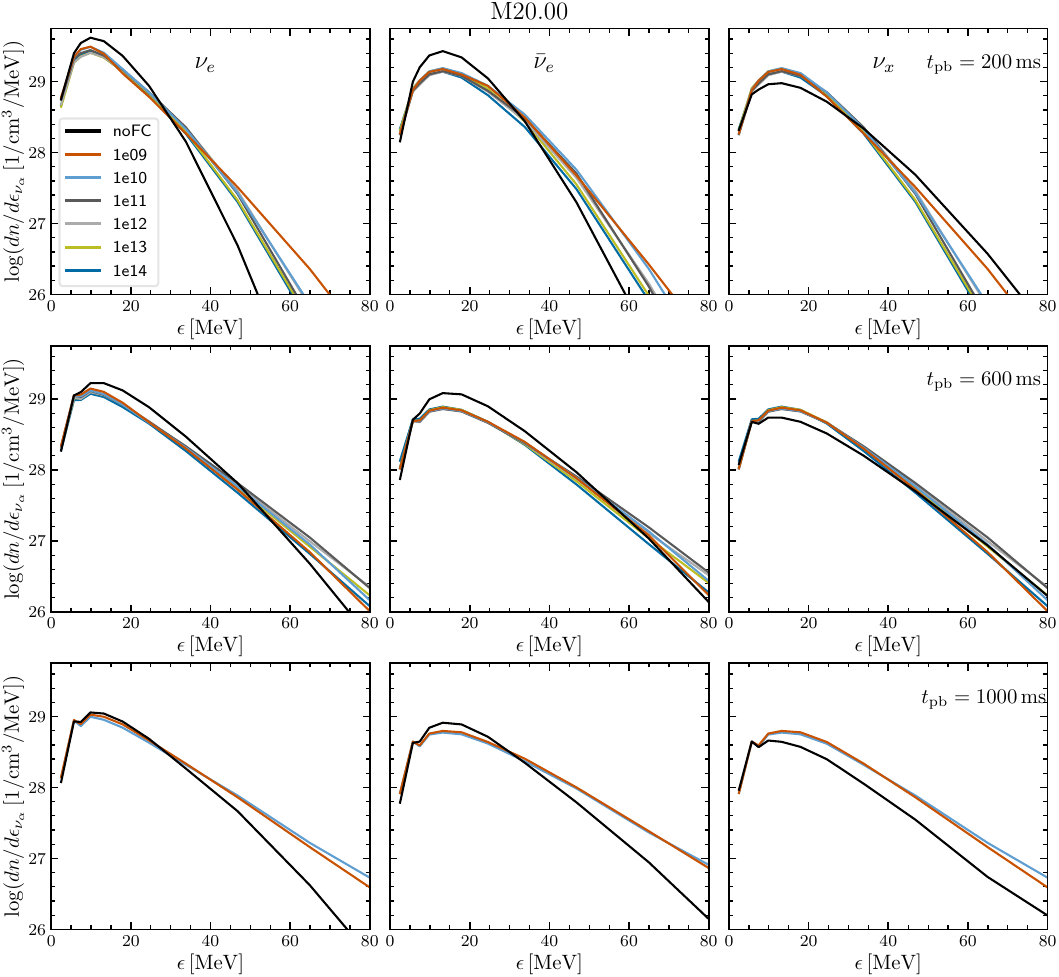}
    \caption{
    Same as Fig.~\ref{fig:Spectra_M11.2}, now for the 20\,M$_\odot$ models, where only noFC yields an explosion. The bottom panels show results only for the noFC, 1e09, and 1e10 models, because these were the only 20\,M$_\odot$ simulations continued beyond 1000\,ms after bounce. As in the 11.2\,M$_\odot$ runs of Fig.~\ref{fig:Spectra_M11.2}, \EtoX conversions lower the spectral peaks of $\nue$ and $\nuebar$, while that of $\nux$ is lifted. The PNS has a larger mass and accretes matter at a high rate in this massive progenitor, so that the spectral tails of $\nue$ and $\nuebar$ ($\nux$) are boosted (suppressed) by \XtoE conversions only above an energy of $\sim$\,30--40\,MeV at 200\,ms after bounce and for $\epsilon \gtrsim 45$--65\,MeV at 600\,ms post bounce. Note that at 1000\,ms the comparison of the spectra of noFC and FC models is affected by shock expansion beginning shortly before that time in the noFC case, whereas the simulations with FCs do not yield explosions. The shock expansion reduces the mass-accretion rate onto the PNS and thus causes a drop of the temperatures in the region of the $\nue$ and $\nuebar$ neutrinospheres, which softens the $\nue$ and $\nuebar$ spectra of the noFC model (black lines).
    }
    \label{fig:Spectra_M20}
\end{figure*}

Figure~\ref{fig:MeanEnergiesComposition} shows the mass-accretion rate (left panel) and the FC-induced enhancement of the mean energy of electron antineutrinos at the time when the composition interface is accreted (right panel), as marked by a colored symbol in the left panel.
Early after bounce the mean energies are enhanced by up to nearly 20\%, but there is a steeply decreasing trend at later times (as discussed later).
This trend is caused by the fact that in the noFC models, the mean energies of the radiated $\nu_e$ and $\bar\nu_e$ increase continuously during the post-bounce accretion prior to an explosion, because these neutrinos are efficiently produced in the accretion mantle of the PNS, which grows in mass and heats up by gravitational settling. 
In contrast, the heavy-lepton neutrinos, which do not interact by charged-current reactions, decouple at higher densities and come from deeper layers.
Since their mean energies do not increase as steeply with time, a crossing of $\langle\epsilon_{\bar\nu_e}\rangle$ and $\langle\epsilon_{\nu_x}\rangle$ (and in extreme cases even of $\langle \epsilon_{\nu_e}\rangle$ and $\langle\epsilon_{\nu_x}\rangle$) can occur at later post-bounce times.
The convergence or even inversion of the mean energies of electron-type and heavy-lepton neutrinos is reflected by the temporal trend visible in the right panel of Fig.~\ref{fig:MeanEnergiesComposition}. 
In the 16, 18, and 19\,M$_\odot$ progenitors mentioned above, a failed explosion is turned into successful shock revival in several cases with FCs (marked by stars, color-coded by ZAMS mass, in Fig.~\ref{fig:MeanEnergiesComposition}), because $\langle \epsilon_{\nuebar} \rangle_\mathrm{FC}$ is still more than 10\% higher than in the corresponding noFC simulation at the time when the inward-falling composition interface arrives at the stalled shock and the mass-accretion rate drops significantly.

The M23.00 simulations (orange open circle) show a similar trend: FCs revive the shock expansion in M23.00-1e09, albeit only at $\sim 600\,\mathrm{ms}$ (Figs.~\ref{fig:M_PNS_over_time} and~\ref{fig:shock-radii-all-models}).
In this model, FCs are active only in a smaller part of the heating region already before the composition interface is accreted.
They enhance neutrino heating, which increases the size of the gain layer and ultimately, when the Si/Si+O interface is accreted, this leads to shock revival (Fig.~\ref{fig:M_PNS_over_time}).
In contrast, M23.00-1e10 fails to explode (just like the M16.00, M18.00, and M19.00 models with $\rhoc>10^{11}\,\gccm$).
Although FCs still boost heating in the heating region at the time of the accretion of the composition interface, FCs in the neutrino-cooling region also enhance neutrino losses, since as time progresses, $\rhoc = 10^{10}\,\gccm$ drifts into the cooling layer (similar to the effect seen in Fig.~9 of~Ref.~\cite{Ehring:2023lcd}).
Enhanced cooling increases the accretion onto the PNS, because the cooling layer contracts and thus drains mass also from the gain layer, which indirectly suppresses shock expansion.
This is visible by an increase of the PNS mass in Fig.~\ref{fig:M_PNS_over_time}, where the effect can be most clearly seen in the M23.00-1e12 and M23.00-1e13 models, in which FCs occur in the cooling region from the beginning.
In the M23.00-1e10 model, the PNS mass is still lower than in the noFC model at early post-bounce times.
However, once FCs start to affect the cooling region (at $\sim 80$\,ms when the \hbox{$\rho_\mathrm{c}$-trajectory} crosses the gain radius in model M23.00-1e10, see Fig.~\ref{fig:M_PNS_over_time}), the PNS mass begins to grow and ultimately exceeds that of the noFC case.
Although the resulting increase in the PNS mass appears to be marginal, it is important to note that it is comparable to the mass of the heating layer.
Interestingly, such an enhancement in the PNS mass may serve as an indicator of FCs taking place in the cooling layer and could thus be a useful tool to diagnose the region where FCs occurred, which might otherwise be difficult to determine in a post-processing analysis.

For progenitors with masses in the range of approximately $12$--$15\,M_{\odot}$ (open circles), the density step is comparatively shallow, which is associated with a reduced tendency to explode.
In these models, even FCs are insufficient to trigger shock revival (see the M14.00 simulations as an example in Fig.~\ref{fig:ShockRadiiOverview}).
Note, however, that it cannot be excluded that a successful explosion is possible by fine-tuning $\rhoc$.

In a \textit{second phase} at times $t_\mathrm{pb}\gtrsim 200$--300\,ms, the impact of FCs on the neutrino heating in the gain layer is different from the first phase.
If a model has not exploded yet, the mass accretion onto the PNS persists and the temperatures in the neutrinosphere region of $\nu_e$ and $\bar\nu_e$ continue to rise.
As described before, the mean energies of (unconverted) radiated $\nue$ and $\nuebar$ therefore continue to grow, more than those of $\nux$, which decouple deeper at higher densities and are not much affected by additional production in the accretion mantle.
This trend of rising mean $\nu_e$ and $\bar\nu_e$ energies in the noFC case reduces the degree to which FCs can increase $\langle \epsilon_{\nue} \rangle$ and $\langle \epsilon_{\nuebar} \rangle$. 

This effect can be inferred by comparing how FCs affect the radiated spectra of all neutrino species (direction-averaged and measured in the fluid frame at a radius of 400\,km) at different times after bounce in the 11.20\,M$_\odot$ simulations in Fig.~\ref{fig:Spectra_M11.2} as an example for exploding models on the one hand, and the impact of FCs on the radiated neutrino spectra in the non-exploding 20.00\,M$_\odot$ models in Fig.~\ref{fig:Spectra_M20} on the other hand.
In the former models, \XtoE conversions lead to a significant enhancement of the high-energy tails of the $\nu_e$ and $\bar\nu_e$ spectra over a wide range of energies, starting just above the spectral peak at about 20\,MeV already, before as well as after shock revival for almost all FC cases, while the high-energy tail of the $\nu_x$ spectrum is substantially reduced.
In contrast, in the 20\,M$_\odot$ models, where only the noFC case develops an explosion later than 1\,s after bounce, the spectral tails of $\nue$ and $\nuebar$ are lifted due to FCs only at energies above $\sim$30\,MeV or higher, which is considerably farther beyond the spectral peaks.
In addition, in the 20\,M$_\odot$ models at late post-bounce times, the non-exploding cases with FCs show boosted $\nux$ spectra from the peak onward all through to higher energies, suggesting considerably enhanced energy loss by the emission of heavy-lepton neutrinos due to \EtoX conversions in the very hot accretion mantle of the PNS.

As a consequence, at these later times, the ratio $\langle \epsilon_{\nue( \nuebar)} \rangle_{\mathrm{FC}}$/$\langle \epsilon_{\nue( \nuebar)} \rangle_{\mathrm{noFC}}$ in non-exploding models is considerably lower than earlier after core bounce, which is obvious from the decreasing trend in Fig.~\ref{fig:MeanEnergiesComposition}.
We even observe cases where $\langle \epsilon_\nu \rangle_{\mathrm{FC}} / \langle \epsilon_\nu \rangle_{\mathrm{noFC}}$ can drop below unity for electron neutrinos and/or antineutrinos at late times.
For this reason shock revival enabled by FCs becomes less and less likely.

These correlations explain our findings for the massive progenitor models M17.00, M20.00, M21.00, M25.00, M26.99, and M40.00.
In these models, we obtain successful shock revival in the absence of FCs, whereas FCs generally tend to suppress it (Figs.~\ref{fig:modelOverview} and~\ref{fig:shock-radii-all-models}).
However, the onset of the explosion here is not triggered by the accretion of the composition interface.
Instead, it occurs at late times, in some cases more than \(1\,\mathrm{s}\) after bounce, and is driven by enhanced neutrino heating as the temperatures of the $\nu_e$ and $\bar\nu_e$ neutrinospheres increase.
Therefore, any potential FC-induced enhancement of neutrino heating in the gain region is substantially reduced.
In addition, as discussed before, FCs can suppress shock revival by increasing neutrino energy losses in the cooling region.
The only exceptions are the 1e09 models of M21.00, M25.00, M26.99, and M40.00, where the high mass-accretion rates lead to the situation that before the shock revival, FCs are limited to the preshock volume and only small regions close to the shock surface during short time intervals.
Therefore FCs do not have a significant impact on the shock dynamics (see the M21.00 models in Fig.~\ref{fig:ShockRadiiOverview}).

The model M40.00 is a special case with respect to $\langle \epsilon_{\nue( \nuebar)} \rangle_{\mathrm{FC}}$/$\langle \epsilon_{\nue( \nuebar)} \rangle_{\mathrm{noFC}}$.
Its extremely high mass-accretion rate causes the PNS to collapse to a BH at $t_\mathrm{pb}\approx 700$\,ms, even with shock revival obtained in M40.00-noFC and M40.00-1e09 about 200\,ms before (Fig.~\ref{fig:shock-radii-all-models}).
The fast growth of the PNS mass also leads to a very steep temporal rise of the luminosities and mean energies of heavy-lepton neutrinos and to the emission of very energetic heavy-lepton neutrinos, for which $\langle \epsilon_{\nu_x}\rangle > \langle \epsilon_{\bar\nu_e}\rangle$ even at later post-bounce times.
However, despite a correspondingly large enhancement of $\langle \epsilon_{\nue( \nuebar)} \rangle_{\mathrm{FC}}$/$\langle \epsilon_{\nue( \nuebar)} \rangle_{\mathrm{noFC}}$ in the case of FCs (see Fig.~\ref{fig:MeanEnergiesComposition}), there is no shock revival in model M40.00-1e10 (and can also not be expected for higher $\rho_\mathrm{c}$).
This can be understood by the fact that the enormous mass-accretion rate leads to a massive neutrino-cooling layer, whose efficient FC-induced loss of neutrino energy and corresponding contraction prohibit shock revival despite the enhanced neutrino heating behind the shock associated with $\langle \epsilon_{\nuebar} \rangle_{\mathrm{FC}}$/$\langle \epsilon_{\nuebar} \rangle_{\mathrm{noFC}} \approx 1.16$. 

\begin{figure*}
    \centering
    \includegraphics{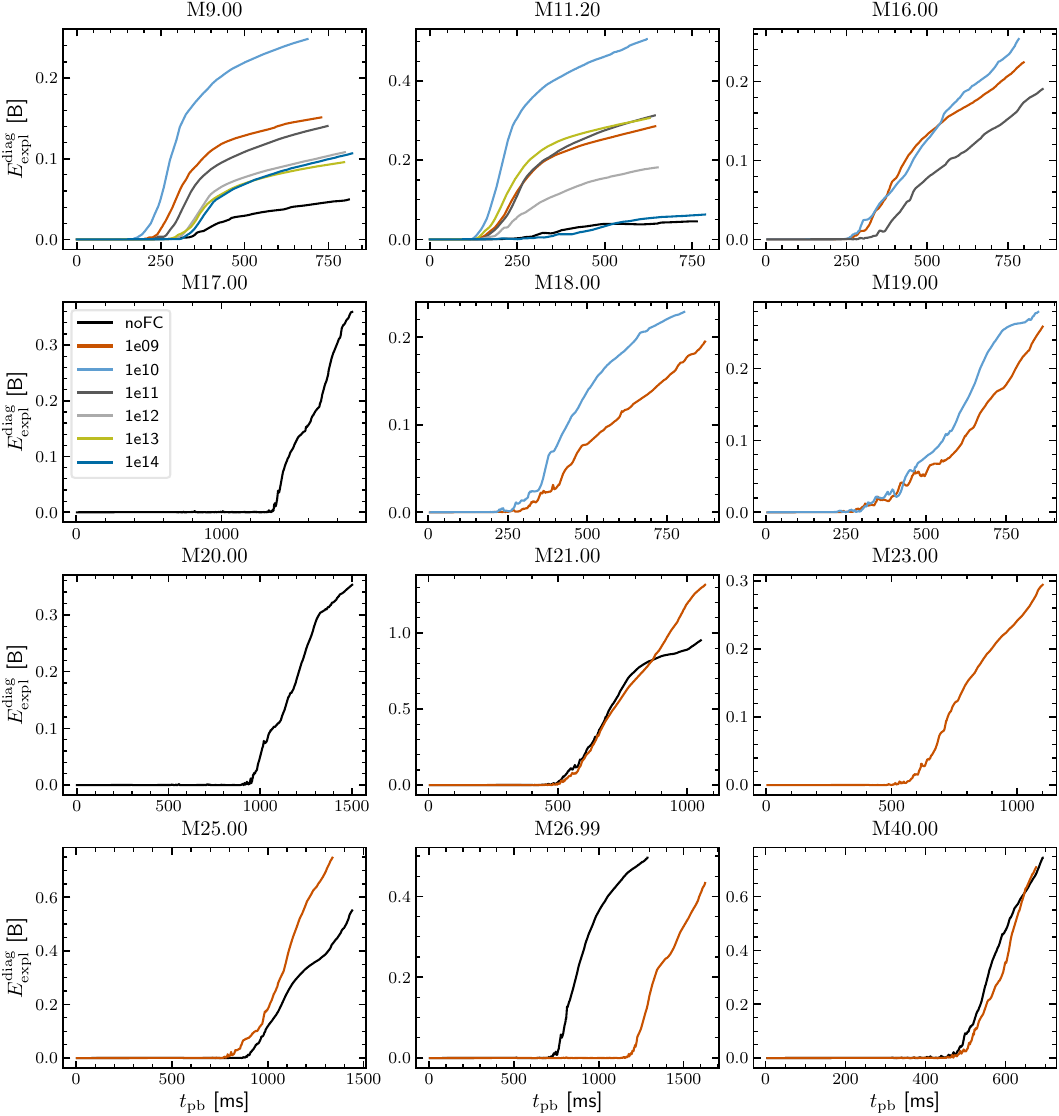}
    \caption{
        Evolution of the explosion energy in exploding models. For the 9.0\,M$_\odot$ and 11.2\,M$_\odot$ progenitors, enhanced neutrino heating by FCs leads to a substantial increase of the explosion energy in all FC cases. 
        For the 16.0\,M$_\odot$, 18.0\,M$_\odot$, and 19.0\,M$_\odot$ progenitors, whose explosions are triggered by FCs at the time of a steep drop of the mass-accretion rate through the shock (Fig.~\ref{fig:MeanEnergiesComposition}), the 1e10 models generally reach higher explosion energies than the 1e09 models, because FCs affect a larger fraction of the gain region. 
        For the higher-mass progenitors (21.0\,M$_\odot$, 25.0\,M$_\odot$, 26.99\,M$_\odot$, and 40.0\,$M_\odot$), shock revival occurs without FCs, and the 1e09 models also show explosions because, until shock revival, FCs take place only in the preshock region.
        All of these models except M26.99 experience shock revival at approximately the same time in the simulations with and without FCs. For the 26.99\,M$_\odot$ progenitor the relatively large difference in the explosion times is probably a consequence of stochastic variations of the hydrodynamic instabilities in the postshock layer. 
        For the 21.0\,M$_\odot$ and 25.0\,M$_\odot$ progenitors, the cases with FCs show a clear tendency toward higher explosion energies. In the 40.0\,M$_\odot$ model, BH formation occurs approximately $150~\mathrm{ms}$ after shock revival. 
        Despite general and systematic trends, stochasticity connected to nonlinear hydrodynamic instabilities may still influence the explosion times and indirectly the explosion energies.
    }
    \label{fig:ExplosionEnergy}
\end{figure*}

If shock revival succeeds, a \textit{third phase} of FC effects on the SN dynamics occurs.
The fast reduction of the mass accretion onto the PNS permits the temperature in the neutrinospheric region to decrease as well.
The mean energies of $\nue$ and $\nuebar$ drop again, at least transiently.
Therefore FCs can produce electron-type neutrinos by \XtoE conversions once again and thus increase the energy deposition in the gain layer.
This effect can be concluded from the enhanced high-energy tails of the $\nue$ and $\nuebar$ spectra after the onset of the explosions in the 11.20\,M$_\odot$ models with FCs in Fig.~\ref{fig:Spectra_M11.2}.
It can generally lead to higher explosion energies in models with FCs, which is clearly visible in our 9.00\,M$_\odot$ and 11.20\,M$_\odot$ explosions and specifically for the phase after shock revival also in models M21.00-1e09 and M25.00-1e09 (see Fig.~\ref{fig:ExplosionEnergy}).
Moreover, explosions strengthened by FCs can reduce the compact remnant mass (as in the low-mass progenitors M9.00 and M11.20, see Table~\ref{tab:ExplodingModels}), and can also have an impact on the nucleosynthesis in ejecta, as we will describe in more detail in the following sections.

A final comment on the 40\,M$_\odot$ simulations seems in order.
Although M40.00-noFC and M40.00-1e09 display shock revival, we do not expect SN-like strong explosions in these models, because the shock expansion sets in only $\sim$\,140--180\,ms before the PNS collapses to a BH, at which time the shock has only reached a radius of less than 2000\,km.
The diagnostic explosion energy at that time (Table~\ref{tab:ExplodingModels}; Sec.~\ref{sec:ExplosionEnergy}) is insufficient to unbind the entire star around the compact remnant.
Therefore most of the stellar matter is likely to fall back into the newly formed BH when the onset of accretion by the BH begins to evacuate its immediate surroundings and the pressure support from the central region abates.
If the shock or a sonic pulse is nevertheless able to reach the stellar surface, it will probably trigger only a low-energy ejection of the hydrogen envelope and possibly partly of the helium shell of the progenitor.
The long-term dynamical evolution beyond the moment of BH creation should be very similar to that obtained for collapsing, BH-forming 60--115\,M$_\odot$ progenitors in Ref.~\cite{Rahman+2022}.
We point out, however, that exactly the same progenitor does not explode in 3D simulations with the \textsc{Vertex} code \cite{Janka2024a, Janka:2025tvf}, although in the corresponding 2D simulations shock revival is found, in line with the \textsc{Alcar} simulations discussed here.
Although we do not expect any of the neutrino-heated matter to be expelled in the 40\,M$_\odot$ simulations, we will still compare the properties of this transiently expanding material for the noFC and 1e09 models in Sec.~\ref{sec:ejecta}.

\subsection{Effects on the explosion energy}
\label{sec:ExplosionEnergy}

We continued the simulations of all exploding models for another 500\,ms after the onset of the explosion, which we define as the time when the angle-averaged shock radius reaches 400\,km (see Table~\ref{tab:ExplodingModels}).
We find that FCs continue to affect neutrino heating and cooling even after the explosion has started.
Although our simulations cover only the very early phase following shock revival, they already reveal several clear trends.

Most strikingly, explosions become more energetic in the low-mass models (M9.00 and M11.20) for all simulations with FCs, with the results strongly depending on the region in which FCs occur, as illustrated in Fig.~\ref{fig:ExplosionEnergy}.
In particular, FCs restricted to the heating region (the~1e10 models) lead to the highest diagnostic explosion energies\footnote{The so-called diagnostic explosion energy is the total (internal plus gravitational plus kinetic) energy integrated over all computational cells of the postshock volume, where this energy is positive.
It does not include the (negative) binding energy of the progenitor star outside the SN shock front.} (Table~\ref{tab:ExplodingModels}).
We find an explosion energy of 0.5\,B (1\,B\,=\,$10^{51}$\,erg) at 500\,ms after shock revival in model M11.20-1e10, which is about 10 times higher than in M11.20-noFC.
This is consistent with an increased specific heating rate in the gain layer that we generally witness in models with FCs during roughly the first 200\,ms after bounce.
Indeed, a few hundred kilometers away from the PNS, the total energy per nucleon can be several times higher in models with FCs.
Another contribution comes from the earlier onset of explosions with FCs, because a larger amount of matter that initially resides close to the PNS is ejected rather than being accreted onto the PNS.
This directly adds to the explosion energy.
But even when the explosion sets in at approximately the same time as in the noFC model, the explosion energy is still higher in models with FCs, as can be seen in M9.00-1e12, M9.00-1e13, and M9.00-1e14 in Table~\ref{tab:ExplodingModels}.

Also in models where explosions are enabled by FCs (M16.00, M18.00, and M19.00), the 1e10 models develop the highest explosion energies, demonstrating that this FC region is the most conducive one to strong explosions.

Enhanced explosion energies with FCs have been obtained previously also in 3D simulations of the same 11.2\,M$_\odot$ progenitor~\cite{Mori:2025cke}.
The authors used the same parametric description of FCs as employed by us and found an even stronger enhancement than in our models.
heir model with $\rhoc=10^{10}\,\gccm$ reached a value close to 1\,B in less than 300\,ms after bounce.
However, they applied the isotropic diffusion source approximation (IDSA)~\cite{Liebendoerfer2009a} in their transport implementation.
Specifically, at $10^{10}\,\gccm$ all $\nux$ are free-streaming, but a fraction of the $\nue$ and $\nuebar$ are still considered to be trapped.
That could imply a larger difference between the flavors, especially at higher energies, and therefore might lead to stronger \XtoE conversion.

In addition to the enhanced heating before the explosion sets in, we witness that FCs can also noticeably increase the explosion energy during the evolution after the explosion has started, even in cases where a significant dynamical effect by FCs before shock revival is absent.
In our simulations the clearest signature for this is present in models M21.00-1e09 and M25.00-1e09, where the explosions are more energetic than in the corresponding cases without FCs (see Fig.~\ref{fig:ExplosionEnergy}), although FCs have only a minor or insignificant impact on the effective heating in the gain region before shock revival and the explosions set in at approximately the same time.
Nevertheless, the calculations with FCs subsequently develop higher explosion energies.
We attribute these enhanced explosion energies to a growing energy contrast between $\nue$ and $\nuebar$ on the one side and $\nux$ on the other side when the accretion onto the PNS decreases after the shock has begun its outward expansion.
This leads to more \XtoE conversions and therefore to stronger neutrino heating.

\begin{figure*}
    \centering
    \includegraphics{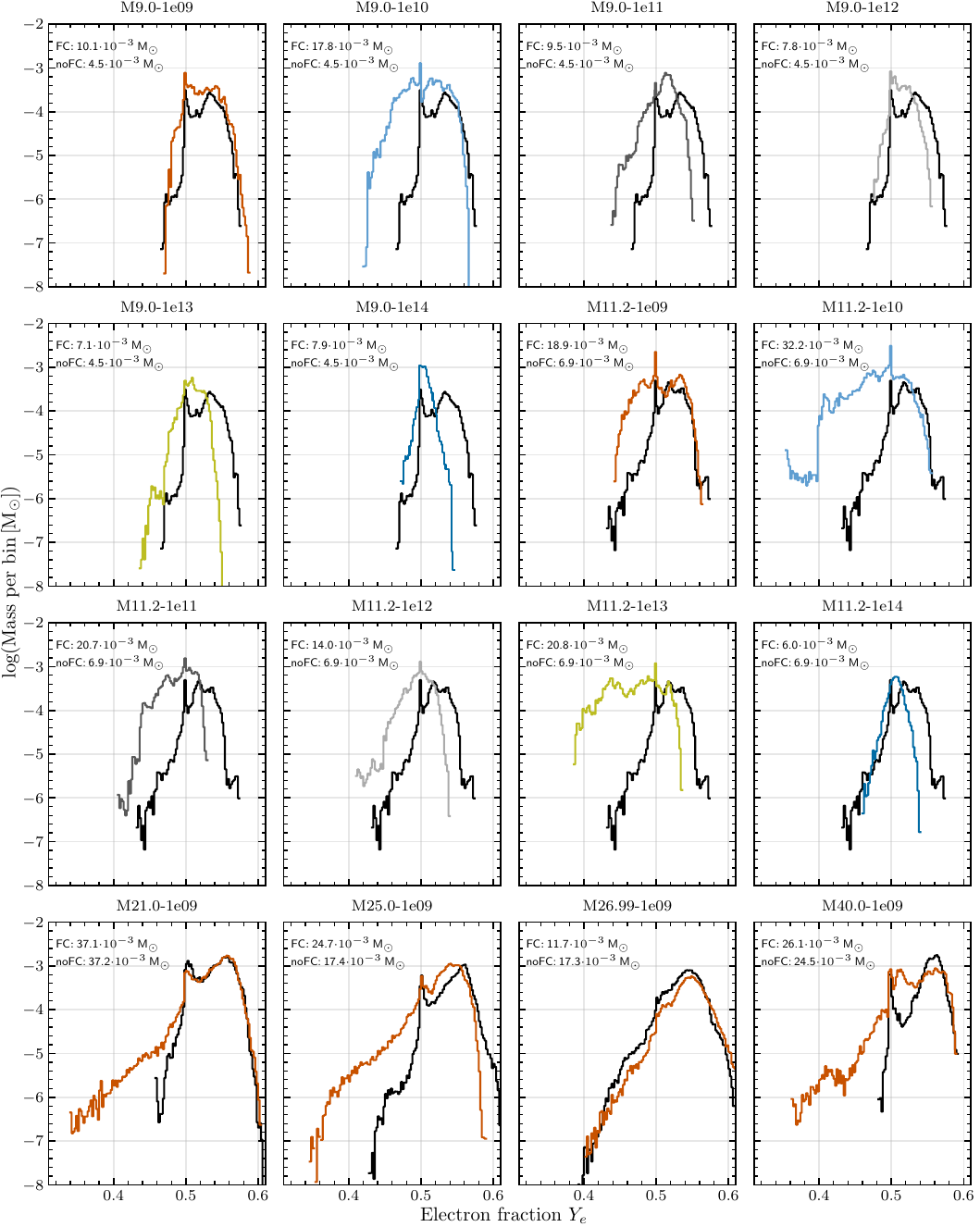}
    \caption{
    Mass distributions of the electron fraction $Y_e$ in the ejecta of models with and without FCs, measured for the outflow passing a sphere at 400\,km. The binning of the histograms is in intervals of 0.002 for the electron fraction. In the panels of this figure, the distributions for progenitors exploding with FCs are compared to the corresponding results of explosions without FCs. The results for the noFC models are represented by black lines and those with FCs by colored ones, using the same color scheme for the FC models as in all other figures. The model names are shown above the panels, and the integrated ejecta masses of the noFC and FC models are given in each panel.
    }
    \label{fig:EjectaComposition_log_a}
\end{figure*}

\begin{figure*}
    \centering
    \includegraphics{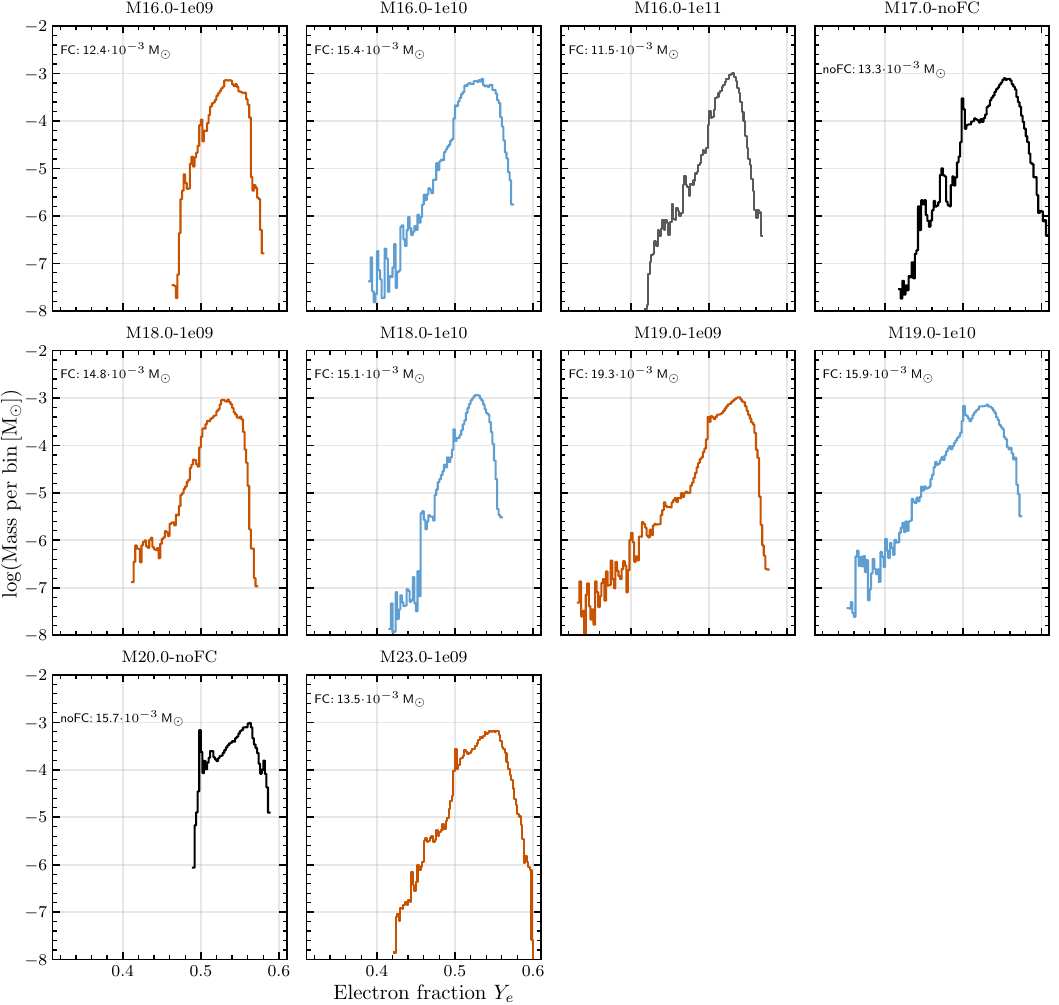}
    \caption{
    Same as Fig.~\ref{fig:EjectaComposition_log_a}, now for those cases where either only the noFC models or only the models with FCs develop explosions.
    }
    \label{fig:EjectaComposition_log_b}
\end{figure*}

\subsection{Effects on the ejecta properties}
\label{sec:ejecta}

FCs also modify the nucleosynthetic conditions in the explosion ejecta.
Figures~\ref{fig:EjectaComposition_log_a} and~\ref{fig:EjectaComposition_log_b} show the distributions of the electron fraction $Y_e$ in the ejecta of all exploding models, accumulated over the first $500\,\mathrm{ms}$ after the onset of the explosions.
Material with $Y_e<0.5$ is of particular interest, because it can contribute to r-process nucleosynthesis. 

In all panels of Figs.~\ref{fig:EjectaComposition_log_a} and~\ref{fig:EjectaComposition_log_b} as well as in Table~\ref{tab:EjectaProperties} we also provide the total ejecta masses $M^{400\,\mathrm{km}}_{\mathrm{out}}$ at the end of our simulations.
$M^{400\,\mathrm{km}}_{\mathrm{out}}$ is defined as the integrated mass of postshock material flowing outward through a sphere of radius 400\,km with positive radial velocity.
In Table~\ref{tab:EjectaProperties} we additionally list the average electron fraction, $\langle Y_e\rangle$, of these ejecta, computed at a radius of 400\,km, too.
Since the shock is highly nonspherical and can transiently retreat below 400\,km in some directions after having exceeded this radius for a while already, we performed the ejecta analysis in all angular directions independently before summing up.
In doing so, mass outflow in a given direction was counted as ejecta only after the SN shock had passed 400\,km in this direction for the last time.
The integration for the ejecta mass was carried out until a simulation was terminated at time $t_{\mathrm{fin}}$ listed in Table~\ref{tab:ExplodingModels}.
Since the evaluation of the ejecta mass at such early times of the simulations is not unambiguous, we repeated the analysis at 800\,km (Table~\ref{tab:EjectaProperties_DistanceComparison} in the Appendix).
The results for the ejecta masses thus obtained are slightly larger in almost all cases, because the evaluation radius encloses a larger fraction of the progenitor's matter, which is swept up by the outward-moving SN shock.
Since this extra matter has not fallen inward to small radii, it has not significantly deleptonized and its $Y_e$ is still close to the initial value of 0.5 in the progenitor shells.
Adding this matter to the ejecta therefore brings the average electron fraction closer to 0.5, which one can see when comparing $\langle Y_e\rangle^{800\,\mathrm{km}}$ with $\langle Y_e\rangle^{400\,\mathrm{km}}$ in Table~\ref{tab:EjectaProperties_DistanceComparison}.
Only in a few models where the shock makes particularly large-amplitude expansion and contraction motions in the early phase of its runaway (M11.20-noFC, M11.20-1e14, M16.00-1e11, M18.00-1e09, M19.00-1e09, M19.00-1e10, see also Fig.~\ref{fig:shock-radii-all-models} in the Appendix), $M^{800\,\mathrm{km}}_{\mathrm{out}}$ is slightly smaller than $M^{400\,\mathrm{km}}_{\mathrm{out}}$.
Overall, however, the agreement is good and the trends between the different models with and without FCs are the same at both evaluation radii.

Naturally, the outflow determined by our analysis until $t_\mathrm{fin}$ provides only a temporary snapshot of the ejecta, its mass and its properties.
It is not a converged result for the final ejecta, because matter expelled after the end of our simulations is not taken into account.
Moreover, we do not expect that a major fraction of the gas flowing out through spheres of 400\,km and 800\,km with velocities up to $\sim$\,$10^9$\,cm\,s$^{-1}$ will remain gravitationally bound, since the explosion energies at $t_\mathrm{fin}$ asymptote to quite high values in the low-mass models or increase quite steeply in our more massive cases, in particular with FCs.
Nevertheless, we cannot exclude that some of the innermost, neutrino-processed ejecta might return by late-time fallback.
We also include our BH-forming 40\,M$_\odot$ models in the comparison of ejecta for noFC and FC here, although the transiently expanding neutrino-heated material will ultimately fall back to end up in the BH.

In explosions of low-mass progenitors, FCs enhance the production of low-$Y_e$ ejecta especially in models that feature an early shock revival.
This result is similar to models of electron-capture SNe (ECSNe)~\cite{Wanajo2011a} and ECSN-like low-mass iron-core SNe~\cite{Stockinger2020a}, though in some of our simulations we find ejecta with even lower electron fractions reaching down to $Y_e<0.4$.
This enhancement is mainly caused by the earlier and more energetic explosions that develop when FCs are present.
The low-$Y_e$ ejecta typically originate from neutron-rich layers near the PNS surface, and they require rapid expansion so that neutrino interactions lack the time to drive the material toward more neutron-proton symmetric conditions with values $Y_e \sim 0.5$. 

An enhancement of low-$Y_e$ material is also present in models M21.00-1e09 and M25.00-1e09 compared to their noFC counterparts.
Shock revival in these models occurs relatively late and the onset of the explosion is hardly affected by FCs, as mentioned before.
The more pronounced low-$Y_e$ wings of the ejecta distributions are consistent with a larger or relative increase of the mean energies of $\nuebar$ compared to those of $\nue$ when comparing the FC cases with their noFC counterparts (see the values of $\langle \epsilon_{\nue}\rangle$ and $\langle \epsilon_{\nuebar}\rangle$ listed in Table~\ref{tab:EjectaProperties}).
This effect favors $\nuebar$ absorption, $\nuebar + p \to n + e^+$, compared to $\nue$ absorption, $\nue + n \to p + e^-$, in the ejecta of the FC models.

A tendency toward more neutron-rich ejecta due to FFCs was also found in nucleosynthesis calculations neglecting the hydrodynamic feedback of FCs~\cite{Fujimoto:2022njj}.
The potential impact of FFCs on nucleosynthesis in the subsequent neutrino-driven wind was investigated in Ref.~\cite{Xiong:2020ntn}.
These studies, however, considered 1D conditions or parametric prescriptions of the neutrino emission lacking self-consistency.

Model M26.99-1e09, which explodes later than M26.99-noFC, is the only case where the $Y_e < 0.5$ wing of the ejecta distribution is slightly reduced compared to the simulation without FCs.
Correspondingly, the average electron fraction, $\langle Y_e\rangle$, in the ejecta of M26.99-1e09 is marginally higher (Table~\ref{tab:EjectaProperties}).
This might be explained by the low $\nue$ and $\nuebar$ luminosities at the late explosion time of M26.99-1e09 (see again Table~\ref{tab:EjectaProperties}), which lead to a somewhat slower neutrino-driven expansion of the ejecta.
Such circumstances permit more efficient $\nue$ and $\nuebar$ absorptions, driving $Y_e$ closer to 0.5 or even to proton-rich conditions.
This connection is suggested by the asymptotic electron-fraction values, $\langle Y_e\rangle_\mathrm{asymp}$, of the ejecta at 400\,km (also listed in Table~\ref{tab:EjectaProperties}).
The $Y_e^\mathrm{asymp}$ were evaluated according to Eq.~(10) in~\cite{Janka:2022krt} by using the angle-averaged but time-dependent luminosities and mean energy moments (computed directly from the numerical spectra) of the radiated $\nu_e$ and $\nuebar$ in the comoving frame of the ejecta medium.
The thus obtained $Y_e^\mathrm{asymp}$ at every time step were then averaged within a time interval of [100, 400]\,ms after the onset of the explosion by applying weights depending on the time-dependent but angle-integrated mass-outflow rates at 400\,km.
Equation~(10) of~\cite{Janka:2022krt} is derived under the assumption of $\nue$-$\nuebar$-absorption equilibrium, in which the reactions $\nuebar + p \to n + e^+$ are balanced by reactions $\nue + n \to p + e^-$.
Slower expansion of the ejecta favors conditions closer to such a reaction equilibrium, which is on the proton-rich side, because in Table~\ref{tab:EjectaProperties} all values of $\langle Y_e\rangle_\mathrm{asymp}$ are higher than 0.5.

Besides the larger amounts of material in the $Y_e < 0.5$ wings of the histograms in Fig.~\ref{fig:EjectaComposition_log_a}, we also witness less matter with $Y_e > 0.5$ in many models with FCs, in which cases the distributions appear to be overall shifted toward lower $Y_e$.
This is consistent with a reduction of $\langle Y_e\rangle$ in the ejecta of these FC models compared to the noFC simulations (Table~\ref{tab:EjectaProperties}).
Very roughly, the same trend from the noFC to the FC models is also visible in the asymptotic electron-fraction values, $\langle Y_e\rangle_\mathrm{asymp}$.
However, the values of $\langle Y_e\rangle_\mathrm{asymp}$ are typically between $\sim$\,5\% and $\sim$\,10\% higher than those of $\langle Y_e\rangle$, because the ejected matter does not have enough time to reach the $\nue$-$\nuebar$-absorption equilibrium.

Naturally, the absolute values of $\langle Y_e\rangle$ do not yield a good quantitative measure of the amount of expelled matter in the low-$Y_e$ wing, because this material accounts only for a minor fraction of the total ejecta mass (see, e.g., the M21.00 models, where the mean $Y_e$ increases from 0.540 in M21.00-noFC to 0.542 in M21.00-1e09 even though the low-$Y_e$ tail is enhanced).
The low-$Y_e$ matter is also not uniformly distributed over the ejecta region, but it is confined to localized neutron-rich domains in space and time.
For this reason the asymptotic values of $\langle Y_e\rangle_\mathrm{asymp}$, which were computed from direction-averaged neutrino quantities and then time-averaged, are even less able to precisely reflect the trends of lower or higher production of low-$Y_e$ ejecta in our different FC models. 

Finally, we point out that the noFC models differ from the FC ones in the strength of the peak of the mass-versus-$Y_e$ distribution around 0.5, just as the FC simulations differ from one another.
These differences are particularly pronounced for the low-mass explosions and somewhat less extreme for the higher-mass models that yield explosions (Fig.~\ref{fig:EjectaComposition_log_a}).
Since we have not performed an analysis of the nucleosynthesis for our simulations, we also list in Table~\ref{tab:EjectaProperties} the mass of ejecta with $0.49<Y_e< 0.51$ as a very rough proxy for the amount of $^{56}$Ni that could be made in the explosion.
It should be kept in mind, however, that a significant fraction of the matter expelled with $Y_e \ge 0.51$ (as well as material still ejected after our simulations were terminated) may also contribute to the $^{56}$Ni production.
We therefore refrain from a detailed discussion of the model dependencies here, also because reliable conclusions on the model systematics are handicapped by the fact that stochasticity plays a significant role in the formation of ejecta structures in 2D models, for which reason the shape of the mass-versus-$Y_e$ distribution on the $Y_e > 0.5$ side can be very different from case to case.
The influence of stochastic variations can be clearly seen, for example, in the 18\,M$_\odot$ and 19\,M$_\odot$ models, which all explode at similar times, with similar energies, quite similar total ejecta masses, and very similar average electron fractions $\langle Y_e\rangle$ of the ejecta (Tables~\ref{tab:ExplodingModels} and~\ref{tab:EjectaProperties}).
Nevertheless, from the 18\,M$_\odot$ simulations the 1e09 FC case ejects more matter with $0.49<Y_e< 0.51$ than the 1e10 model, whereas for the 19\,M$_\odot$ explosions it is the other way around, despite the somewhat larger total ejecta mass in M19.00-1e09.

Overall, we can conclude that the higher-energy explosions are usually associated with larger integrated ejecta masses, because stronger neutrino heating drives more neutrino-heated matter outward.
Stronger explosions also tend to produce more ejecta with $0.49<Y_e< 0.51$, and explosions of the 1e10 models are generally the most extreme ones.
However, there are outliers from these general trends, for example, M21.00-noFC and M21.00-1e09 or M9.00-1e14 and M11.20-1e14, which explode weakly, but eject unusually large amounts of $0.49<Y_e< 0.51$ matter, also relative to their total ejecta masses $M_\mathrm{out}^{400\,\mathrm{km}}$ (Table~\ref{tab:EjectaProperties}).
The main message here is, that similar to the explosion energy, the expected production of $^{56}$Ni can be significantly increased by FCs, though the detailed relation between these two explosion properties seems to be complex, at least in 2D.
Both of them, when compared to observed properties of CCSNe, may be used to constrain the impact of FCs on the neutrino-driven mechanism that powers the blast wave in the deepest interior of the dying stars.
We will return to this aspect in Sec.~\ref{sec:Summary}.

\begin{table*}
\caption{
Properties of the early ejecta in models with shock revival. $M^{400\,\mathrm{km}}_{\mathrm{out}}$ is the ejecta mass measured at a radius of 400\,km (for the exact determination, see Sec.~\ref{sec:ejecta}), $\langle Y_e \rangle$ is the mean electron fraction of these ejecta at 400\,km, and $M_{0.49<Y_e<0.51}$ is the ejecta mass with $0.49<Y_e<0.51$, which can be considered as a rough proxy for the synthesized $^{56}$Ni mass.
$\langle L_{\nu_i}\rangle$ and $\langle \epsilon_{\nu_i}\rangle$ are the time-averaged (energy-integrated) luminosities and mean energies of all neutrino species ($\nu_i = \nu_e, \bar\nu_e, \nu_x$), measured in the observer frame and averaged over all directions and over the time interval of [100, 400]\,ms after the onset of the explosion. The mean energies are calculated as the averaged luminosities divided by the analogously averaged number fluxes.
$\langle Y_e\rangle_{\mathrm{asymp}}$ is the asymptotic mean electron fraction in the neutrino-heated outflow at 400\,km that can be expected for a $\nu_e$ and $\nuebar$ absorption equilibrium, again averaged over a time interval of [100, 400]\,ms after the onset of the explosion (see Sec.~\ref{sec:ejecta} for details). Note that $\langle Y_e\rangle_{\mathrm{asymp}}$ calculated in this way and $\langle Y_e\rangle$ are not averaged for the same time intervals. For models M40.00-noFC and M40.00-1e09, which form BHs within less than 200\,ms after the onset of explosion, the time when the PNS collapses to a BH sets the endpoint of the time averaging.
\label{tab:EjectaProperties}}
\begin{ruledtabular}
\begin{tabular}{ c | c c c | c c c c c | c c}
Label  & $M^{400\,\mathrm{km}}_{\mathrm{out}}$  & $\langle Y_e \rangle $ & $M_{0.49<Y_e<0.51}$  &       $\langle L_{\nu_e} \rangle$           & $\langle \epsilon_{\nu_e} \rangle$     &    $\langle L_{\bar{\nu}_e} \rangle$        & $\langle \epsilon_{\bar{\nu}_e} \rangle$     & $\langle Y_e \rangle_\mathrm{asymp} $ &       $\langle L_{\nu_x} \rangle$           & $\langle \epsilon_{\nu_x} \rangle$      \\
       &    $[10^{-3}\,\mathrm{M}_{\odot}]$     &                        &    $[10^{-3}\,\mathrm{M}_{\odot}]$     & $[10^{51}\,\mathrm{erg}\,\mathrm{s}^{-1}]$  &         $[\mathrm{MeV}]$       & $[10^{51}\,\mathrm{erg}\,\mathrm{s}^{-1}]$  &         $[\mathrm{MeV}]$       &                        & $[10^{51}\,\mathrm{erg}\,\mathrm{s}^{-1}]$  &         $[\mathrm{MeV}]$        \\
\hline
M9.00-noFC   &  4.519 & 0.529 &  0.900 & 10.9 & 10.8 & 10.5 & 14.3 & 0.569 & 11.3 & 15.6 \\
M9.00-1e09   & 10.130 & 0.523 &  3.078 & 13.8 & 12.0 & 13.4 & 15.8 & 0.574 & 10.6 & 14.5 \\
M9.00-1e10   & 17.757 & 0.506 &  4.420 & 14.3 & 11.8 & 13.9 & 15.7 & 0.570 & 10.9 & 14.4 \\
M9.00-1e11   &  9.532 & 0.511 &  2.858 & 13.4 & 11.7 & 13.8 & 16.0 & 0.541 & 10.1 & 14.0 \\
M9.00-1e12   &  7.796 & 0.513 &  3.497 & 12.7 & 11.7 & 13.3 & 15.9 & 0.538 &  9.6 & 13.8 \\
M9.00-1e13   &  7.065 & 0.510 &  3.404 & 12.3 & 11.5 & 13.2 & 15.5 & 0.535 &  9.5 & 13.5 \\
M9.00-1e14   &  7.861 & 0.505 &  6.201 & 11.3 & 11.3 & 13.1 & 15.0 & 0.518 &  9.1 & 12.9 \\
\hline
M11.20-noFC  &  6.945 & 0.522 &  1.293 & 14.4 & 11.7 & 13.6 & 14.9 & 0.582 & 11.7 & 15.7 \\
M11.20-1e09  & 18.938 & 0.506 &  6.003 & 15.0 & 11.8 & 14.3 & 15.6 & 0.578 & 11.4 & 14.5 \\
M11.20-1e10  & 32.159 & 0.484 &  9.890 & 15.2 & 11.6 & 14.6 & 15.6 & 0.571 & 11.4 & 14.2 \\
M11.20-1e11  & 20.651 & 0.491 &  8.446 & 15.4 & 11.6 & 15.3 & 15.9 & 0.551 & 11.4 & 14.0 \\
M11.20-1e12  & 13.963 & 0.497 &  7.164 & 15.6 & 11.6 & 15.4 & 15.7 & 0.558 & 11.6 & 13.9 \\
M11.20-1e13  & 20.844 & 0.470 &  4.698 & 14.5 & 11.2 & 15.5 & 15.2 & 0.538 & 11.2 & 13.2 \\
M11.20-1e14  &  5.989 & 0.506 &  3.873 & 13.5 & 11.9 & 14.4 & 15.2 & 0.549 & 10.9 & 13.6 \\
\hline
M16.00-1e09  & 12.364 & 0.536 &  0.520 & 19.3 & 13.0 & 18.5 & 16.5 & 0.579 & 15.3 & 15.5 \\
M16.00-1e10  & 15.376 & 0.529 &  1.614 & 18.8 & 12.7 & 18.3 & 16.4 & 0.573 & 14.8 & 15.1 \\
M16.00-1e11  & 11.522 & 0.525 &  1.044 & 18.4 & 13.0 & 18.3 & 16.8 & 0.560 & 14.7 & 15.2 \\
\hline
M17.00-noFC  & 13.298 & 0.548 &  0.869 & 21.6 & 16.7 & 21.5 & 19.3 & 0.575 & 14.5 & 17.9 \\
\hline
M18.00-1e09  & 14.831 & 0.529 &  1.479 & 19.3 & 13.4 & 18.6 & 17.0 & 0.576 & 15.5 & 15.9 \\
M18.00-1e10  & 15.060 & 0.526 &  1.241 & 19.8 & 13.2 & 19.0 & 16.8 & 0.575 & 15.8 & 15.7 \\
\hline
M19.00-1e09  & 19.293 & 0.529 &  2.623 & 22.2 & 13.7 & 21.1 & 17.3 & 0.578 & 17.8 & 16.2 \\
M19.00-1e10  & 15.943 & 0.521 &  3.172 & 22.5 & 13.7 & 21.5 & 17.4 & 0.573 & 17.8 & 16.1 \\
\hline
M20.00-noFC  & 15.721 & 0.546 &  1.460 & 25.0 & 16.1 & 24.8 & 18.8 & 0.576 & 15.8 & 17.8 \\
\hline
M21.00-noFC  & 37.162 & 0.540 &  6.404 & 29.0 & 15.2 & 27.9 & 18.1 & 0.583 & 21.5 & 18.4 \\
M21.00-1e09  & 37.111 & 0.542 &  4.429 & 29.6 & 16.2 & 28.6 & 19.7 & 0.571 & 25.0 & 18.5 \\
\hline
M23.00-1e09  & 13.491 & 0.539 &  1.022 & 19.8 & 14.2 & 19.2 & 17.6 & 0.576 & 16.3 & 16.5 \\
\hline
M25.00-noFC  & 17.408 & 0.546 &  1.802 & 23.5 & 15.7 & 23.2 & 18.5 & 0.577 & 16.4 & 17.8 \\
M25.00-1e09  & 24.657 & 0.535 &  2.743 & 21.9 & 15.5 & 21.6 & 18.9 & 0.566 & 18.5 & 17.8 \\
\hline
M26.99-noFC  & 17.321 & 0.540 &  1.265 & 25.6 & 15.7 & 25.0 & 18.6 & 0.578 & 17.6 & 18.0 \\
M26.99-1e09  & 11.733 & 0.545 &  0.602 & 19.9 & 16.4 & 19.8 & 19.4 & 0.566 & 17.4 & 18.2 \\
\hline
M40.00-noFC  & 24.475 & 0.552 &  1.843 & 38.6 & 16.4 & 37.1 & 19.3 & 0.585 & 26.1 & 19.4 \\
M40.00-1e09  & 26.138 & 0.538 &  4.391 & 33.2 & 16.5 & 31.9 & 20.0 & 0.576 & 28.2 & 18.9 \\
\end{tabular}
\end{ruledtabular}
\end{table*}

\subsection{Effects on the properties of the emerging neutron star}

Because higher explosion energies correlate tightly with an earlier onset of the explosions and larger neutrino-heated ejecta masses, one can expect correspondingly lower masses of the compact remnants.
Table~\ref{tab:ExplodingModels} lists the baryonic masses of the PNSs as well as the corresponding gravitational masses at the end of our simulations.
The gravitational masses were computed as 
\begin{equation}
   M_{\mathrm{PNS,g}}(t_\mathrm{fin}) = M_{\mathrm{PNS,b}}(t_\mathrm{fin}) - \frac{1}{c^2}\,E_\nu(t_\mathrm{fin})\,, 
   \label{eq:mpnsgrav}
\end{equation}
with the total energy radiated in neutrinos of all species,
\begin{equation}
E_\nu(t_\mathrm{fin}) = \int_{t_\mathrm{start}}^{t_\mathrm{fin}} dt\,(L_{\nu_e} + L_{\bar\nu_e} + 4 L_{\nu_x})\,,
   \label{eq:enuetot}
\end{equation}
measured in the observer frame at a large distance from the source.
Here, $t_\mathrm{start}$ and $t_\mathrm{fin}$ are the start time and end time of our simulations, and $L_{\nu_x}$ is the luminosity emitted in a single kind of heavy-lepton neutrinos and antineutrinos.

\begin{table*}[!]
    \caption{Lowest NS masses reported (all in [$\Msol$]).}
    \begin{ruledtabular}
    \centering
\begin{tabular}{l|ccccc}
Reference &  $M_{\mathrm{NS,b}}$ &  $M_{\mathrm{NS,g}}$ for $R_\mathrm{NS} = 11$\,km &  $M_{\mathrm{NS,g}}$ for $R_\mathrm{NS} = 12$\,km &  $M_{\mathrm{NS,g}}$ for $R_\mathrm{NS} = 13$\,km &  $M_{\mathrm{NS,g}}$                   \\
          &                      &  from Eq.~(36) of~\cite{Lattimer2001a}            &  from Eq.~(36) of~\cite{Lattimer2001a}            &  from Eq.~(36) of~\cite{Lattimer2001a}            &  from Eq.~(35) of~\cite{Lattimer2001a} \\
\hline
Our model set                       &   1.291 &   1.171 &   1.180 &   1.188 &   1.175 \\
Suwa et al.~\cite{Suwa2018b}        &   1.287 &   1.168 &   1.177 &   1.184 &   1.172 \\
Radice et al.~\cite{Radice2017a}    &   1.294 &   1.174 &   1.183 &   1.190 &   1.178 \\
M\"uller et al.~\cite{Mueller2025a} &   1.313 &   1.189 &   1.199 &   1.206 &   1.193 \\         
    \end{tabular}
    \end{ruledtabular}
    \label{table:NSmasscomparison}
\end{table*}

The unusually fast shock revival enabled by FCs in the light progenitors leads to particularly low masses of the compact remnant, which we define as the mass residing at densities $\rho > 10^{11}$\,$\gccm$.
In the most extreme case, M11.20-1e10, the baryonic mass of the PNS at 500\,ms after shock revival is only as low as 1.291\,M$_\odot$.
Since the explosion is very strong in this model, we do not expect any significant further accretion and later fallback onto the PNS in this low-mass progenitor.
Therefore this is one of the lowest NS masses obtained in state-of-the-art, self-consistent, multidimensional CCSN simulations so far, which we want to discuss in comparison to observations as well as record-low NS masses announced for other simulations in the recent literature.

The final gravitational mass of a cold NS is very sensitive to the still incompletely known supranuclear EoS of NS matter.
Since our simulations were performed only with one example for such an EoS and not continued into the final cold state, we estimate the gravitational mass of our cold remnant by using Eq.~(36) of Ref.~\cite{Lattimer2001a}.
Accordingly, we obtain gravitational masses of (1.171, 1.180, 1.188)\,M$_\odot$ for final NS radii of (11, 12, 13)\,km (Table~\ref{table:NSmasscomparison}).
The SFHo EoS used in our simulations yields a NS radius of $\sim$\,12\,km in this mass range.

Given these uncertainties, the compact remnant in model M11.20-1e10 is consistent with the mass of 1.174$\pm$0.004\,M$_{\odot}$ reported for the companion of the pulsar in the short-period binary pulsar system J0453+1559 ~\cite{Martinez2015a}.
This is the smallest mass of a NS precisely determined by observations, if this compact object is indeed a NS, as justified solely by the orbital eccentricity of the system (see Ref.~\cite{Tauris2019a} for an alternative explanation with a white dwarf).
Such low-mass NSs provide important tests of stellar evolution theory and our understanding of the CCSN explosion mechanism, because typically the masses of the degenerate cores even of low-mass progenitors do not fall significantly below $\sim$\,1.3\,M$_{\odot}$, which is a value that is hardly compatible with J0453+1559.

Other recent theoretical studies were focused on this progenitor question.
The 3D core-collapse simulations in Ref.~\cite{Mueller2025a} were initiated with carefully selected low-mass iron-core progenitor models covering the ZAMS mass range from 9.45\,M$_{\odot}$ to 9.95\,M$_{\odot}$ and CO-core masses from 1.481\,M$_{\odot}$ to 1.585\,M$_{\odot}$.
The authors reported a minimal gravitational NS mass of 1.192\,M$_{\odot}$.
This estimate was based on Eq.~(35) in Ref.~\cite{Lattimer2001a} (going back to Ref.~\cite{Lattimer1989a}), which is accurate to at best about $\pm$20\%~\cite{Lattimer2001a}.
For the baryonic NS mass of 1.313\,M$_{\odot}$ obtained in the corresponding simulation of Ref.~\cite{Mueller2025a}, the more accurate Eq.~(36) of Ref.~\cite{Lattimer2001a} yields a gravitational mass of 1.199\,M$_{\odot}$ for a final NS radius of 12\,km (Table~\ref{table:NSmasscomparison}).

In Ref.~\cite{Radice2017a} an 8.8\,M$_{\odot}$ ONeMg-core progenitor \cite{Nomoto1984a, Nomoto1987c} of an ECSN was considered, whose computed explosion left a NS with a baryonic mass of 1.294\,M$_{\odot}$ and a gravitational mass of 1.188\,M$_{\odot}$ at the end of the 2D simulations ($\sim$\,0.6\,s after bounce).
Again using Eq.~(36) of Ref.~\cite{Lattimer2001a}, this leads to a final gravitational mass of 1.183\,M$_\odot$ for a radius of 12\,km (Table~\ref{table:NSmasscomparison}).
But the authors caution the reader about missing physics during the collapse phase in their simulations with the \textsc{Fornax} code, and they also mention the differences between their results and other 1D and 2D simulations that yield baryonic NS masses between 1.347\,M$_\odot$~\cite{Fischer2010a} and about 1.36\,M$_\odot$ (\cite{Kitaura+2006, Janka+2008, Huedepohl2010a}; with the exact value depending on the nuclear EoS and the dimension of the simulation) for this progenitor.
Moreover, in this context it is worth noting that the \textsc{Fornax} code is known to produce explosions more easily than other codes and thus for a larger variety of progenitors~\cite{Janka:2025tvf}.
Since these explosions are connected to earlier shock revival and become more energetic (see discussions in \cite{Bollig2021a, Lella+2026}), the NS masses also tend to be lower, analogous to the effect that we see in our models with FCs compared to the noFC cases. 

Furthermore, the authors of Ref.~\cite{Suwa2018b} pointed out that the lowest NS masses might not be expected from the lowest-mass progenitors connected to ECSNe.
Instead, they reported a minimal baryonic NS mass as low as 1.287\,M$_{\odot}$ from low-mass iron-core progenitors with ZAMS masses between 9.35\,M$_\odot$ and 9.60\,M$_\odot$, which were assumed to have been stripped to their bare CO cores (with masses between 1.37\,M$_\odot$ and 1.42\,M$_\odot$) by losing their H- and He-rich envelopes in the interaction with a companion NS in a binary system.
Using Eq.~(35) of Ref.~\cite{Lattimer2001a}, the authors estimated a minimal NS gravitational mass of 1.172\,M$_\odot$, which needs to be compared to 1.177\,M$_\odot$ from Eq.~(36) of Ref.~\cite{Lattimer2001a} and a NS radius of 12\,km (Table~\ref{table:NSmasscomparison}).
However, in the 2D simulations of this work the approximate IDSA method was applied for the neutrino transport.

Our simulations demonstrate that similarly low NS masses can be obtained when FCs are active in less special progenitor conditions.
This is in line with results in Ref.~\cite{Gogilashvili:2026kef} for a set of 1D simulations, using the same parametric FC description as applied by us.
The explosion of a 9.75\,M$_{\odot}$ progenitor in this model set with FCs assumed at $\rho \le \rho_\mathrm{c} = 10^9$\,g\,cm$^{-3}$ led to a NS with a baryonic mass of 1.269\,M$_{\odot}$, corresponding to a gravitational mass of 1.162\,M$_{\odot}$ when again a final radius of 12\,km is used in Eq.~(36) of Ref.~\cite{Lattimer2001a}.
However, this result cannot be directly compared to ours, because the authors employed a very different definition for the radius and mass of the compact remnant.
The latter was considered to be the mass enclosed by a flavor- and energy-averaged neutrinosphere radius.
According to Fig.~1 of Ref.~\cite{Gogilashvili:2026kef}, at late times after bounce this radius can be located at densities significantly higher than the $10^{11}\,\gccm$ where we place the NS radius.
Obviously, this difference implies a substantial underestimation of the NS masses in Ref.~\cite{Gogilashvili:2026kef} (which is the reason why we do not include their result in Table~\ref{table:NSmasscomparison}).
Moreover, the CCSN calculations in that work were performed with a version of the GR1D code~\cite{OConnor2010a} that included a parametric (mixing-length-like) treatment to mimic the effects of multidimensional, turbulent mass motions in the postshock volume.
This allows one to obtain successful explosions in 1D simulations, but unavoidably it adds an extra layer of uncertainty that is difficult to gauge.
Specifically, during the explosion phase, while the bulk of the matter is already expanding, the mass of the compact remnant can still increase by accretion connected to concurrent downflows.
Such multicomponent flows can, at best, be estimated only very approximately in 1D simulations.

Finally, it is worth noting that NSs with the smallest masses are generally expected to originate from low-energy explosions of low-mass progenitors (e.g., \cite{Stockinger2020a, Burrows2024b}).
Yet, we find the greatest enhancement of the explosion energies by FCs for such low-mass progenitors, leading to compact remnants with even lower masses.
In CCSN models of higher-mass progenitors FCs have a far weaker impact on the explosion energies, as discussed in Sec.~\ref{sec:ExplosionEnergy}.
These findings might blur the traditional correlation between NS mass and explosion energy.
However, validating this hypothesis requires a more comprehensive fundamental understanding and more rigorous numerical treatment of FCs in SN cores as well as long-term simulations following the evolution until the explosion energy has converged and fallback accretion has ceased, which takes at least a few seconds after the onset of the explosion and even longer for late-time fallback.

\subsection{Comparison to previous works}

Some basic trends concluded from our results can also be witnessed in other studies focused specifically on FFCs, despite the fact that there are important differences in the treatment of the neutrino transport and in the implementation of FCs (i.e., the criterion for where these occur and how they affect the neutrino distributions).
Correspondingly, the results also differ in many details.

The authors of Ref.~\cite{Wang:2025nii} found FFCs mainly near or outside the shock, where they have modest dynamical impact and lead only to slightly earlier explosions in some progenitors.
This is consistent with our 1e09 models.
Their 2D simulations of the $25\,M_\odot$ progenitor also roughly resemble our M25.00-noFC and M25.00-1e10 models in the effect that FFCs temporarily enhance shock expansion, but after $\sim$\,300\,ms the shock retreats relative to the no-FFC case.
The latter then produces an explosion, whereas the simulation with FFCs fails. 
Similar to our simulations, Refs.~\cite{Wang:2025nii, Wang:2025ihh} obtained an earlier explosion with FFCs for the 9\,M$_\odot$ progenitor, but the difference compared to the 2D model without FFCs in those papers is small, probably because the no-FFC model explodes too early for FFCs to have a large influence on the shock revival.
The 2D simulation of the 18\,M$_\odot$ progenitor without FFCs in Ref.~\cite{Wang:2025nii} produces an explosion, in contrast to our noFC model, but in Ref.~\cite{Wang:2025ihh} the authors reported delays of the onset of the explosion by up to a factor of two for this star, dependent on the closure prescription they adopted for the neutrino angular moments.
It is also worth noting that simulations with the \textsc{Fornax} code seem to generally exhibit higher $\nu_e$ and $\bar{\nu}_e$ mean energies relative to most other state-of-the-art codes~\cite{Oconnor2018c}.
Therefore a reduced potential impact of FCs in this setup can be expected.

Moreover, in the models of Ref.~\cite{Wang:2025ihh} FFCs appear only a few hundred milliseconds after bounce.
Our simulations, which are intended to capture a larger variety of well-motivated FC scenarios (e.g., also slow modes~\cite{Fiorillo:2025gkw}), show that the limited impact of FFCs in the \textsc{Fornax} simulations should not be understood as a general outcome of FCs, but as the result of one specific kind of FC phenomenon implemented in specific hydrodynamical CCSN models.
Ref.~\cite{Wang:2025ihh} also proposed a ``quasi-equipartition'' as the final state of FFCs and suggested that the effect of FCs could be captured by means of post-processing.
This might be sufficient for the neutrino properties measured by a distant observer.
However, our analysis of the ejected matter shows that the properties of neutrino-heated outflows that are relevant for CCSN nucleosynthesis also depend on the neutrino spectra and luminosities even in cases where the explosions are not significantly influenced by FCs.
This implies that the $Y_e$ distribution of the ejecta should be determined by self-consistent (on-the-fly) calculations in the presence of FCs.

CCSN calculations with Boltzmann neutrino transport in Ref.~\cite{Akaho:2026kff} spotted short-duration FFC regions even as deep as $\sim$\,$10^{12}\,\gccm$.
This study obtained an earlier explosion of the 9\,M$_\odot$ model with FFCs, which resembles our 1e09, 1e10, and 1e11 simulations of this star, whereas the 12, 16, and 20\,M$_\odot$ progenitors in this work showed no enhanced tendency to explode with FFC, compatible with what we would expect on grounds of our simulations when FFCs develop late.
The authors interpreted these results as a bifurcation connected to different mass-accretion rates in different progenitors.
This variation with the progenitor mass and compactness is basically compatible with our reasoning that different mass-accretion rates systematically translate into different time-dependent relations between the mean energies of electron-type neutrinos and those of heavy-lepton neutrinos, which are the relevant diagnostic quantities to gauge the impact of FCs in our models.

In Refs.~\cite{Gogilashvili:2026kef, Gogilashvili:2026epg} CCSN simulations in 1D with a parametric implementation of FCs very similar to ours were presented for a very large set of stellar progenitors.
This work confirmed the basic FC effects already discussed for 1D and 2D simulations in Refs.~\cite{Ehring:2023lcd, Ehring:2023abs}, though now for a much bigger sample of progenitors, namely that FCs in the heating (cooling) region tend to enhance heating (cooling).
However, this study with its approximate treatment of postshock convection and turbulence, which favors explosions in the vast majority of collapsing stars, found hardly any cases where FCs turned failed shock revival into successful explosions.
Instead, adding FCs mainly increased the number of BH formation events across the ZAMS-mass range of core-collapse progenitors.
Our simulations show that contrary to these results, FCs can very well lead to successful explosions of progenitors that do not explode in our noFC runs, implying that FCs may also lower the fraction of BH-forming cases.

Overall, these comparisons with results in other publications support our conclusion that the impact of FCs depends crucially on where and when they occur during the post-bounce evolution, and FCs can have a different impact in different progenitors.
Moreover, these comparisons also demonstrate that the consequences of FCs depend very sensitively on the numerical treatment of the neutrino transport and CCSN physics, which is presently not converged for codes used by different groups~\cite{Janka:2025tvf}.

\section{\label{sec:Summary}Summary and Conclusions}

We have performed 89 self-consistent 2D neutrino-hydrodynamic CCSN simulations of 16 progenitors, in the mass range \hbox{9--40\,M$_\odot$}, to systematically study the impact of neutrino FCs.
We examined the explosion \hbox{behavior}, explosion energy, compact remnant mass, and the nucleo\-synthesis-relevant electron-fraction distribution in the early explosion ejecta.
Our parametric treatment covers different FC scenarios, including possible early SFCs, and allows us to vary the regions in which FCs occur.

We find that the impact of FCs on CCSN dynamics depends strongly on time and progenitor properties.
The effects on neutrino heating in the gain region can be understood in terms of three distinct phases, each tied to the evolving thermal state of the neutrinospheric region and corresponding spectra of the emitted neutrinos.
(i)~Shortly after core bounce, FCs in the gain region enhance neutrino heating and can promote shock revival.
(ii)~At intermediate times during continued accretion, they tend to reduce heating and can prevent shock revival.
(iii)~After successful shock revival, FCs can again enhance neutrino heating and strengthen the explosion through a faster and more sustained rise in explosion energy.

This time dependence causes a bifurcated response across progenitors: for some stars, FCs strengthen the explosion or turn a failed SN into a successful one, whereas for others, they prevent an explosion altogether.
FCs can also substantially increase the explosion energy, reduce the compact remnant mass, and enhance the ejection of material favorable for the production of $^{56}$Ni and neutron-rich trans-iron nuclei.

In the first phase, up to $t_{\mathrm{pb}}\sim200$--300\,ms, FCs enhance neutrino heating because $\nux$ dominate the high-energy spectral tails and \XtoE conversions therefore harden the $\nue$ and $\nuebar$ spectra.
This effect is strongest in M9.00 and M11.20, facilitating earlier and more energetic explosions in line with previous findings~\cite{Ehring:2023abs, Mori:2025cke}.
Earlier shock revival with FCs features a general trend, but it is not universal and superimposed by stochastic timing differences.
In contrast to the low-mass models, M16.00, M18.00, and M19.00 fail to explode without FCs, although they get close to shock revival when the Si/Si+O composition interface is accreted through the shock.
FC-enhanced heating now triggers explosions because the mean energies of $\nue$ and $\nuebar$ still exceed the noFC ones by up to $\sim$10\%.
Similarly, M23.00-noFC does not explode, whereas M23.00-1e09 features shock revival.

These M23.00 models also show the sensitivity to \emph{where} FCs happen, since the shock revival in the 1e09 case begins only quite late at $\sim$\,600\,ms, when FCs take place in the outermost part of the gain region close to the shock surface.
In contrast, M23.00-1e10 fails because FCs also occur in the cooling region, where they generally tend to accelerate energy losses.
In the $\sim$12--15\,$\Msol$ range, however, the shallower density steps at the Si/Si+O composition interface are associated with a weak tendency to explode, explaining the absence of a shock revival in these models even with FCs.

When PNS mass accretion continues in models that do not explode in the early post-bounce phase, temperatures in the neutrinospheric region steadily rise.
The mean energies of accretion-produced $\nue$ and $\nuebar$ then also increase, approaching those of $\nux$ or even exceeding them.
This marks the transition into the second phase, in which $\langle \epsilon_{\nue,\nuebar} \rangle_{\mathrm{FC}}/\langle \epsilon_{\nue,\nuebar} \rangle_{\mathrm{noFC}}$ steadily decline.
From $t_{\mathrm{pb}}\sim 200$--300\,ms onward, shock revival enabled by FCs becomes increasingly unlikely.
This trend is seen in our high-mass progenitors with 17.00, 20.00, 21.00, 25.00, 26.99, and 40.00\,M$_\odot$, where shock revival without FCs occurs late.
Here FCs generally suppress or delay the explosion, both by enhancing energy losses in the neutrino-decoupling and cooling regions~\cite{Ehring:2023lcd, Ehring:2023abs} and by reducing neutrino heating as the spectral contrast between electron-flavor and heavy-lepton neutrinos diminishes.

The only systematic exceptions are the 1e09 models of progenitors with ZAMS masses above 20\,M$_\odot$ and very high mass-accretion rates (due to very high compactness $\xi_{2.0}>0.45$; M21.00, M25.00, M26.99, and M40.00), where FCs are confined to the preshock region until shock revival.
FCs therefore have little impact on the hydrodynamic evolution before the explosion.

If shock revival succeeds, our models enter a third phase, in which the reduced mass-accretion rate onto the PNS allows the temperatures in the neutrinospheric region to drop.
The mean energies of $\nue$ and $\nuebar$ decrease again, and the renewed dominance of heavy-lepton neutrinos in the high-energy tails permits FCs to enhance heating once again by electron-flavor neutrinos generated via \XtoE conversions.
While the explosion energies are boosted most strongly in the low-mass models (our M9.00 and M11.20 cases), the effect is clearest in M21.00-1e09 and M25.00-1e09, whose explosions begin at nearly the same time as without FCs.
Therefore, the impact on shock revival is small, but nevertheless explosion energies become substantially higher.

Overall, FCs tend to raise explosion energies in successful explosions.
Low-mass progenitors (M9.00, M11.20) show a strong increase, which is largest for $\rho_{\mathrm c}=10^{10}\,\gccm$; for example, M11.20-1e10 reaches 0.5\,B at 500\,ms after shock revival, about 10 times the explosion energy of M11.20-noFC.
This is connected mainly to higher gain-layer heating in the early post-bounce phase and correspondingly more mass being ejected rather than accreted onto the PNS.
The same superiority of the $\rho_{\mathrm c}=10^{10}\,\gccm$ cases holds for models whose explosion is only enabled by FCs (M16.00, M18.00, M19.00).
But FCs can also amplify the explosion energy without any significant influence on the shock revival as in the 1e09 versions of our M21.00 and M25.00 models.

FCs also lead to a larger amount of neutrino-heated ejecta and alter the nucleosynthetic conditions in these outflows, as reflected in the mass distributions of the electron fraction ($Y_e$) accumulated over the first 500\,ms after shock revival.
The general trends that can be witnessed in almost all models where explosions with and without FCs can be compared are enhanced ejecta masses of matter with $Y_e$ around 0.5 as well as higher amounts of neutron-rich material expelled with $Y_e$ reaching down to values below 0.4.
Such small values of $Y_e$ do not appear in any of our explosions without FCs.
In our explosions of low-mass progenitors (M9.00 and M11.20), the early shock revival causes the fast ejection of very neutron-rich matter from layers close to the PNS.
This low-$Y_e$ outflow expands too quickly for neutrino interactions to drive $Y_e$ back toward the precollapse value of 0.5.
The situation is different in the high-mass models M21.00-1e09 and M25.00-1e09, where the late shock revival is unaffected by FCs.
Here the higher production of low-$Y_e$ ejecta is consistent with an FC-driven stronger relative increase of $\langle\epsilon_{\nuebar}\rangle$ than of $\langle\epsilon_{\nue}\rangle$.
This favors $\nuebar+p\to n+e^+$ over $\nue+n \to p+e^-$ and thus lowers the electron fraction $Y_e$ in the neutrino-processed outflow. 

The enhanced ejection of material with $Y_e \sim 0.5$ and $Y_e \ll 0.5$ suggests that CCSNe, in particular of low-mass progenitors, might produce considerably more $^{56}$Ni as well as light and even intermediate r-process elements (possibly up to the silver region~\cite{Wanajo2011a}) caused by FCs.
Particularly the higher explosion energies and $^{56}$Ni masses might allow one to set constraints on FC scenarios based on a comparison of predicted SN properties with observations of low-energy and low-luminosity SNe, whose progenitors can also be constrained by independent observations.
Quantitative theoretical predictions, however, require 3D and longer-term simulations, a more detailed and physics-instructed treatment of FCs, and a comprehensive nucleosynthesis analysis of the explosion models. 

The rapid, FC-induced shock revival in low-mass progenitors also leads to remarkably low NS masses.
Our most extreme case is M11.20-1e10, where the NS at 500\,ms after the beginning of the explosion possesses a baryonic mass of 1.291\,$\Msol$, which corresponds to a gravitational mass between $\sim$\,1.17\,$\Msol$ and $\sim$\,1.19\,$\Msol$ of the final, cold NS, depending on the NS radius and thus the nuclear EoS.
The M9.00 series exhibits the same trend.
Our lowest NS mass value is basically compatible with the smallest well-determined NS mass ($1.174\pm 0.004$\,M$_\odot$) in the binary pulsar J0453+1559~\cite{Martinez2015a} and is comparable to the record-low theoretical results based on multidimensional CCSN simulations announced in other papers \cite{Radice2017a, Suwa2018b, Mueller2025a}.
In contrast to these works, however, we do not refer to any special progenitor conditions such as extremely low masses or ONeMg composition of the degenerate stellar cores.
Instead, we invoke FCs in more normal progenitors as a possible formation mechanism of very-low-mass NSs.

A number of findings in our simulations broadly agree with basic effects also reported from studies specifically of FFCs, despite differences in the detailed treatment and criteria for their occurrence.
For example, FFCs generally cause modest dynamical effects when they take place near or outside the shock.
This was also witnessed in Refs.~\cite{Wang:2025nii, Wang:2025ihh} and is in line with our models where FCs occur in the preshock region.
In contrast, when FCs happen early after bounce in the postshock volume, their substantial impact on the explosion in our models is well compatible with the role of FFCs in 2D simulations with elaborate Boltzmann neutrino transport, which permitted the identification of the relevant regions of flavor-lepton-number angular crossings more reliably~\cite{Akaho:2026kff}.
However, different from 1D SN simulations including a parametrized description of postshock turbulence, which aimed at exploring the consequences of FCs during the core collapse of a very large grid of progenitors in Refs.~\cite{Gogilashvili:2026kef, Gogilashvili:2026epg}, we found that FCs enable shock revival in a considerable subset of our progenitors (for 16, 18, 19, and 23\,M$_\odot$) that did not explode without FCs.

In Ref.~\cite{Ehring:2023abs}, we hypothesized on grounds of a few models that FCs might cure the red supergiant (RSG) problem, i.e., the discrepancy between successful shock revival in multidimensional core-collapse simulations of progenitors with ZAMS masses $\gtrsim$17--20\,M$_\odot$ \cite{Burrows:2020qrp, Burrows2020a} and the lack of observed Type II SNe in this mass range.
With our larger set of progenitors we explicitly probed this range and confirmed that FCs tend to suppress explosions for $M \gtrsim 20$\,M$_\odot$ (see also Ref.~\cite{Gogilashvili:2026epg}).
In addition, we identified an explanation for this effect in the increasingly more energetic $\nue$ and $\nuebar$ spectra of continuously accreting PNSs.
This favors \EtoX FCs at later post-bounce times, which is not helpful for late-time shock revival.
We also point out that higher explosion energies of low-mass progenitors and less likely explosions of high-mass (high-compactness) progenitors in the presence of FCs may imply interesting modifications of current theoretical predictions of correlations between progenitor and explosion properties~\cite{Burrows2024b}.

All in all, our results demonstrate that the direction and magnitude of FC effects in CCSNe depend not only on \textit{where} FCs happen in the SN environment but also on \textit{when} they become active during post-bounce evolution.
Since the criteria for the occurrence of SFCs are satisfied from the earliest moments after bounce onward \cite{Fiorillo:2025gkw} and SFCs could therefore be the most important FC mechanism affecting neutrino heating in the early post-bounce phase, our study strongly motivates the inclusion of SFCs in CCSN simulations, where their presence can also redefine the conditions for the development of FFCs.
While the FC treatment in our models can be motivated by prescriptions for the 1D, single-energy asymptotic states of slow modes, future studies should implement more realistic prescriptions as they become available.
In summary, we conclude that it is well possible that SFCs could play an important role in the dynamics of CCSNe, an issue that warrants further investigation.

\begin{acknowledgments}
J.E.'s research at Academia Sinica is funded by the Academia Sinica Postdoctoral Scholar Program under grant No. AS-PD-1142-M01-2.
In Garching, this work was supported by the Deutsche Forschungsgemeinschaft (DFG, German Research Foundation) through the Collaborative Research Centre ``Neutrinos and Dark Matter in Astro- and Particle Physics (NDM)'' SFB-1258\,--\,283604770 and under Germany's Excellence Strategy through the Cluster of Excellence ORIGINS EXC-2094/2\,--\,390783311.
We also acknowledge the use of the following software: \textsc{Matplotlib}~\cite{Matplotlib2007}, \textsc{NumPy}~\cite{NumPy2020}, \textsc{SciPy}~\cite{SciPy2020}, and \textsc{IPython}~\cite{IPython2007}.
\end{acknowledgments}

\appendix

\begin{figure*}
    \centering
    \includegraphics[angle=90,width=\textwidth]{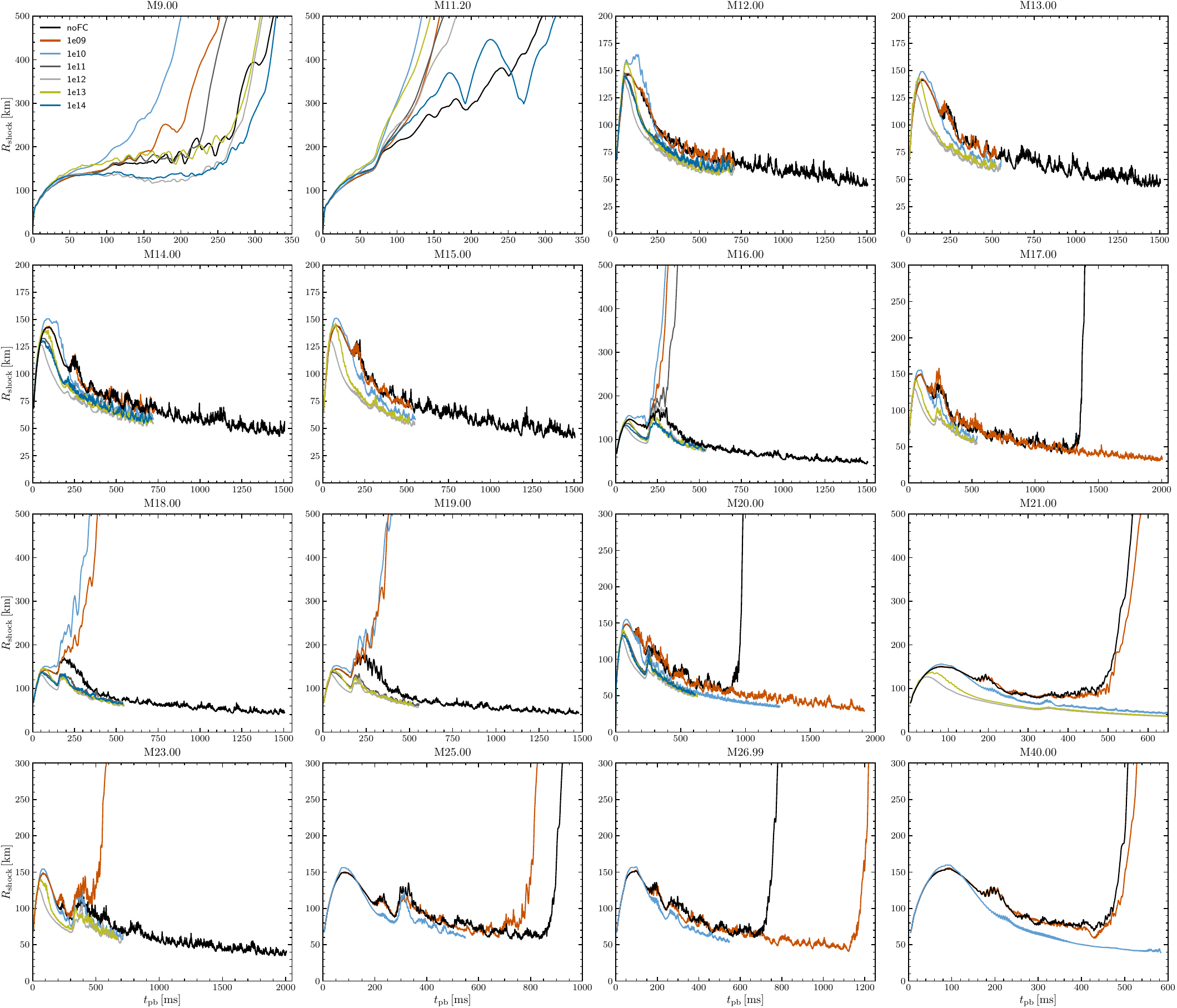}
    \caption{
    Angle-averaged shock radii versus time for all of our models.
    }
    \label{fig:shock-radii-all-models}
\end{figure*}

\section{Supplemental figure and table}

In this Appendix we provide additional information that supports the discussion in the main text.
Figure~\ref{fig:shock-radii-all-models} shows the time evolution of the angle-averaged shock radii of all of our computed models, which is relevant for the results described in Sec.~\ref{sec:SNoutcome}.
The plots display the entire simulated evolution periods, in particular of the non-exploding cases.
Some of the very late explosions might be favored by the axisymmetry of the 2D geometry, where the polar axis is a preferred direction that channels the fluid flow by its reflective boundary condition and thus can facilitate shock expansion.
Such axis effects may also support the shock revival in models M40.00-noFC and M40.00-1e09.

\begin{table}
\caption{
Total ejecta masses and corresponding mean electron fractions for the time-integrated outflow through spheres at radii of 400\,km and 800\,km.
\label{tab:EjectaProperties_DistanceComparison}}
\begin{ruledtabular}
\begin{tabular}{ c | c c | c c}
Label  & $M^{400\,\mathrm{km}}_{\mathrm{out}}$   & $\langle Y_e\rangle^{400\,\mathrm{km}}$ & $M^{800\,\mathrm{km}}_{\mathrm{out}}$   & $\langle Y_e\rangle^{800\,\mathrm{km}}$  \\
       &    $[10^{-3}\,\mathrm{M}_{\odot}]$      &                                         &    $[10^{-3}\,\mathrm{M}_{\odot}]$      &                                          \\
\hline
M9.00-noFC &  4.519 & 0.529 &  4.788 & 0.522 \\
M9.00-1e09 & 10.130 & 0.523 & 11.925 & 0.518 \\
M9.00-1e10 & 17.757 & 0.506 & 20.778 & 0.505 \\
M9.00-1e11 &  9.532 & 0.511 & 12.047 & 0.508 \\
M9.00-1e12 &  7.796 & 0.513 &  9.269 & 0.511 \\
M9.00-1e13 &  7.065 & 0.510 &  8.280 & 0.507 \\
M9.00-1e14 &  7.861 & 0.505 &  8.664 & 0.504 \\
\hline
M11.20-noFC &  6.945 & 0.522 &  6.378 & 0.519 \\
M11.20-1e09 & 18.938 & 0.506 & 24.248 & 0.505 \\
M11.20-1e10 & 32.159 & 0.484 & 36.686 & 0.487 \\
M11.20-1e11 & 20.651 & 0.491 & 23.535 & 0.493 \\
M11.20-1e12 & 13.963 & 0.497 & 15.473 & 0.497 \\
M11.20-1e13 & 20.844 & 0.470 & 26.343 & 0.480 \\
M11.20-1e14 &  5.989 & 0.506 &  5.594 & 0.506 \\
\hline
M16.00-1e09 & 12.364 & 0.536 & 12.899 & 0.533 \\
M16.00-1e10 & 15.376 & 0.529 & 16.046 & 0.522 \\
M16.00-1e11 & 11.522 & 0.525 & 11.388 & 0.521 \\
\hline
M17.00-noFC & 13.298 & 0.548 & 16.889 & 0.533 \\
\hline
M18.00-1e09 & 14.831 & 0.529 & 14.524 & 0.524 \\
M18.00-1e10 & 15.060 & 0.526 & 15.319 & 0.524 \\
\hline
M19.00-1e09 & 19.293 & 0.529 & 18.494 & 0.524 \\
M19.00-1e10 & 15.943 & 0.521 & 15.136 & 0.520 \\
\hline
M20.00-noFC & 15.721 & 0.546 & 22.545 & 0.526 \\
\hline
M21.00-noFC & 37.162 & 0.540 & 40.289 & 0.534 \\
M21.00-1e09 & 37.111 & 0.542 & 40.255 & 0.537 \\
\hline
M23.00-1e09 & 13.491 & 0.539 & 13.658 & 0.536 \\
\hline
M25.00-noFC & 17.408 & 0.546 & 21.391 & 0.534 \\
M25.00-1e09 & 24.657 & 0.535 & 26.827 & 0.527 \\
\hline
M26.99-noFC & 17.321 & 0.540 & 18.670 & 0.536 \\
M26.99-1e09 & 11.733 & 0.545 & 12.232 & 0.542 \\
\hline
M40.00-noFC & 24.475 & 0.552 & 27.536 & 0.540 \\
M40.00-1e09 & 26.138 & 0.538 & 30.357 & 0.527 \\
\end{tabular}
\end{ruledtabular}
\end{table}

In Table~\ref{tab:EjectaProperties_DistanceComparison}, the total ejecta masses and corresponding mean electron fractions, $\langle Y_e\rangle$, of these outflows are listed for all models that exhibit shock revival.
The ejecta are integrated and added up for all angular directions from the moment when the SN shock in each considered direction expands outward beyond a chosen radius $r_0$ for the last time until the end of the simulation.
The values of $\langle Y_e\rangle$ are determined when the outflows cross the sphere with radius $r_0$.
In Table~\ref{tab:EjectaProperties_DistanceComparison}, the results for $r_0 = 400$\,km and $r_0 = 800$\,km are compared.
They are discussed in detail in Sec.~\ref{sec:ejecta}.

\bibliographystyle{JHEP}
\bibliography{References}

\end{document}